%% file: main.tex
\documentclass[conference]{IEEEtran}

\usepackage{cite}
\usepackage{graphicx}
\usepackage{amsmath,amssymb}
\usepackage{booktabs}
\usepackage{pifont}
\usepackage{capt-of}
\usepackage{colortbl}
\usepackage{array}
\usepackage{multirow}
\usepackage{tabularx}
\usepackage{ragged2e}
\usepackage{wasysym}
\usepackage[most]{tcolorbox}
\usepackage{url}
\usepackage[hidelinks]{hyperref}


\usepackage[T1]{fontenc}
\usepackage[shrink=30]{microtype}
\IEEEoverridecommandlockouts
\begin{document}

\title{AutoArsenal: Automating the Repair and Verification of In-the-Wild RCE Exploits}

\hypersetup{pdftitle={AutoArsenal: Automating the Repair and Verification of In-the-Wild RCE Exploits},pdfauthor={Qi Liu, He Zhang, Yujun Wang, Geng Hong, Mengying Wu, Yuan Zhang, Min Yang}}
\author{
  \IEEEauthorblockN{Qi Liu\textsuperscript{1,*}, He Zhang\textsuperscript{1,*}, Yujun Wang\textsuperscript{1}, Geng Hong\textsuperscript{1}, Mengying Wu\textsuperscript{2}, Yuan Zhang\textsuperscript{1}, Min Yang\textsuperscript{1}}
  \IEEEauthorblockA{\textsuperscript{1}Fudan University, China\qquad \textsuperscript{2}Nanyang Technological University, Singapore\\[2pt]
    {\small\ttfamily qiliu25@m.fudan.edu.cn, zhangh26@m.fudan.edu.cn, yujunwang22@m.fudan.edu.cn}\\
    {\small\ttfamily ghong@fudan.edu.cn, mengying.wu@ntu.edu.sg, yuanxzhang@fudan.edu.cn, m\_yang@fudan.edu.cn}}
  \thanks{\textsuperscript{*}These authors contributed equally to this work.}
}

\maketitle

\begin{abstract}
Public code repositories host a large collection of in-the-wild exploits for disclosed vulnerabilities, but availability does not imply usability. These scripts are often unverified and fail because their target environments are missing, their dependencies are undocumented, or their code contains logic defects. Recovering a functional exploit therefore requires reconstructing the vulnerable target, diagnosing failures through execution, repairing the script, and verifying its effect independently of the script's output.

In this paper, we present AutoArsenal, an autonomous multi-agent system for recovering and independently validating public in-the-wild remote code execution (RCE) exploits within containerized, script-driven workflows. AutoArsenal couples constraint-driven target construction, execution-guided exploit repair, and target-side verification. The constructed environment provides runtime evidence for fault localization and iterative repair, while target-side state changes independently confirm command execution. Across 422 vulnerable environments constructed and validated for 177 real-world services, AutoArsenal evaluates 608 public exploit scripts and recovers 346 verified, functional RCE exploits. On a 100-case comparison, AutoArsenal achieves a 60\% verified exploitation rate, 10$\times$ that of direct execution of the original scripts. These results demonstrate the feasibility of recovering verified exploit artifacts at scale and characterize the limitations of the in-the-wild exploit ecosystem.
\end{abstract}

\input{sections/1-introduction}
\input{sections/2-background}
\input{sections/3-motivation}
\input{sections/4-challenge}
\input{sections/6-implementation}
\input{sections/5-evaluation}
\input{sections/7-discussion}
\input{sections/8-related-work}
\input{sections/9-conclusion}

\section*{Ethics Considerations}
We introduce AutoArsenal to assist security researchers and practitioners in validating the real-world exploitability of publicly disclosed vulnerabilities, a task that currently requires significant manual effort due to the widespread unreliability of in-the-wild exploit scripts. Recognizing the ethical risks associated with automated exploit repair, we followed a set of design principles throughout our research to strictly limit the scope to known vulnerabilities, maintain full experimental isolation, and control the dissemination of execution-ready artifacts.

\noindent\textbf{Institutional oversight and research scope.}
This work was reviewed and approved by our institution's Responsible AI Committee, which examined the experimental design and confirmed that our safety controls are consistent with responsible security research guidelines. Because the study involves only publicly available software systems and no human subjects or private data, it separately qualifies for IRB exemption. Our scope is strictly bounded to known vulnerabilities documented in the NVD~\cite{nist_nvd_feeds}: AutoArsenal repairs and verifies exploits for publicly disclosed CVEs and does not perform zero-day discovery or novel vulnerability generation. Should our evaluation uncover previously undocumented exploitation behaviors, we will proactively disclose these findings through appropriate responsible disclosure channels before any public release.

\noindent\textbf{Experimental safety controls.}
All exploit execution and verification is performed inside a fully isolated, offline Docker network. No experiment involves external production systems or IP addresses outside the controlled testbed. Access to source code, vulnerable environments, and exploit artifacts is restricted to authorized research personnel. Every testing session is logged and audited to ensure compliance with our institutional ethical standards and to provide a traceable record against unauthorized use.

\noindent\textbf{Controlled artifact release.}
We recognize that releasing a large collection of execution-ready exploits carries direct offensive risk, regardless of our intent. Accordingly, we adopt a tiered release policy. The AutoArsenal framework source code, 100 released target environments with their corresponding verified exploits, and reference indexes linking all CVEs to their original public in-the-wild repositories are openly available to support reproducibility. The complete set of 422 target environments and 346 scripts verified is \textbf{not} fully released. Researchers from recognized academic institutions or industrial security laboratories may apply for full access; applicants must provide institutional verification and sign a Responsible Use Agreement committing to defensive and authorized use only. We carefully review every application before granting access.

\noindent\textbf{Risk--benefit assessment.}
The residual risk of this work is bounded: all targets are already publicly known CVEs, all experimentation occurs in isolation, and execution-ready artifacts are access-controlled. Against this, the defensive benefit is substantial—security teams gain a practical tool for confirming exploitability, prioritizing remediation, and evaluating patch effectiveness at scale. We are confident that the societal value of enabling reliable, automated vulnerability validation outweighs the risks, and that our dissemination controls are sufficient to prevent the work from being repurposed for offensive use.

\input{references}
\appendices

\section{Open Science}
The publicly released artifacts are available on Zenodo \url{https://zenodo.org/records/22023000}~\cite{autoarsenal2026zenodo}.

\noindent\textbf{Publicly Released Artifacts:}
\begin{enumerate}
  \item AutoArsenal Source Code: The complete framework implementation in Python, including all agent modules and the multi-agent scheduler.
  \item Released Target Environments (100): Docker Compose configurations, Dockerfiles, and startup scripts for 100 representative vulnerable targets, enabling direct reproduction of the core pipeline evaluation.
  \item Verified Exploit Collection (100): Containerized, standardized exploit scripts with corresponding \texttt{manual.md} and Dockerfiles for each of the 100 released targets, verified via state-based inspection.
  \item Complete Target CVE List: The CVE identifiers for all 422 validated target environments used in our large-scale evaluation.
  \item Arsenal Reference Index: A complete index of CVE identifiers for all verified exploits, each annotated with the URL of its corresponding original in-the-wild exploit repository on GitHub. This index contains only links to the original public repositories and does not include repaired exploit artifacts.
\end{enumerate}

\noindent\textbf{Artifacts Restricted to Vetted Researchers:} The complete set of 422 target environments and 346 scripts verified are not fully released due to the security risks associated with distributing ready-to-use artifacts at scale. Researchers from recognized academic institutions or industrial security laboratories may request full access by contacting the authors and signing a Responsible Use Agreement.

\input{sections/appendix}

\end{document}

%% file: sections/1-introduction.tex
\section{Introduction}
Exploits are essential artifacts for vulnerability reproduction, risk assessment, and patch verification. With the rapid growth of vulnerability disclosures (CVEs)~\cite{cybersecuritynews_nist_backlog,edgescan2025}, public code repositories such as GitHub~\cite{github} have hosted a massive collection of in-the-wild exploit scripts~\cite{cyentia_github,Yadmani2025SecurePoCAH}. These resources lower the barrier for security researchers to access proof-of-concept (PoC) code. However, the widespread \textit{\textbf{availability}} of an exploit does not equate to its immediate \textit{\textbf{usability}}. Recent empirical studies~\cite{tao2024aeas,Yadmani2025SecurePoCAH} highlight that public repositories often contain inconsistent, low-quality, and even malicious artifacts.

These scripts are often unmaintained and tied to their authors' local environments. They may contain logic errors, depend on undocumented runtime settings, and omit the vulnerable target needed for reproduction~\cite{tao2024aeas}.
Consequently, when a newly disclosed CVE pertains to one of an organization's deployed services, vulnerability analysts must reconstruct the target, repair the public script, and verify its effect before they can assess exploitability, prioritize remediation, or validate a patch.

To address this gap, the industry has traditionally relied on manually curated frameworks like Metasploit~\cite{metasploit}, which ensure high quality through rigorous standardization. However, this expert-driven model is labor-intensive and often lags behind~\cite{f5labs2023evolving} the disclosure of new threats. Recently, Large Language Models (LLMs) have shown promise in automated code generation~\cite{chen2021codex}.
However, existing static LLM approaches suffer from limited success rates and lack automated verification capabilities~\cite{pearce2022examining,11361549, peng-etal-2025-pwngpt}. These studies indicate that without runtime feedback, LLMs tend to ``hallucinate'' fixes or miss errors that only emerge during live interaction~\cite{11361549,pearce2022examining}.

\textit{Automating the transformation of broken scripts into functional exploits} faces multiple technical challenges. First, locating \textit{the cause of exploit failures} is difficult. In the wild, exploits are typically released without a corresponding vulnerable target. When an execution fails, it is often unclear whether the root cause lies in a logical flaw within the script or a configuration mismatch in the target environment. Second, even if the failure is localized, automated repair remains difficult due to \textit{the heterogeneity of exploit implementations}. In-the-wild scripts typically lack standardization, exhibiting a wide range of coding styles and logic structures~\cite{tao2024aeas}. This inconsistency makes it challenging for automated tools to comprehend the execution context and repair without disrupting the original functionality.
Finally, verifying exploitation \textit{success is unreliable} using output-based text analysis. Since exploits lack a standard success indicator, existing methods often rely on parsing the exploit's output~\cite{gezgin2026cant}. However, straightforward approaches like regular expressions cannot cover the vast variations in success messages, leading to frequent false positives~\cite{hu2025sok} or missed detections. Similarly, relying solely on LLMs is unreliable: models often mistake generic status messages (e.g., ``Exploit finished'') for actual proof of success, leading to incorrect conclusions. This requires a strict verification standard that goes beyond simple text matching.

\begin{figure*}[t]
    \centering
    \includegraphics[width=1\linewidth]{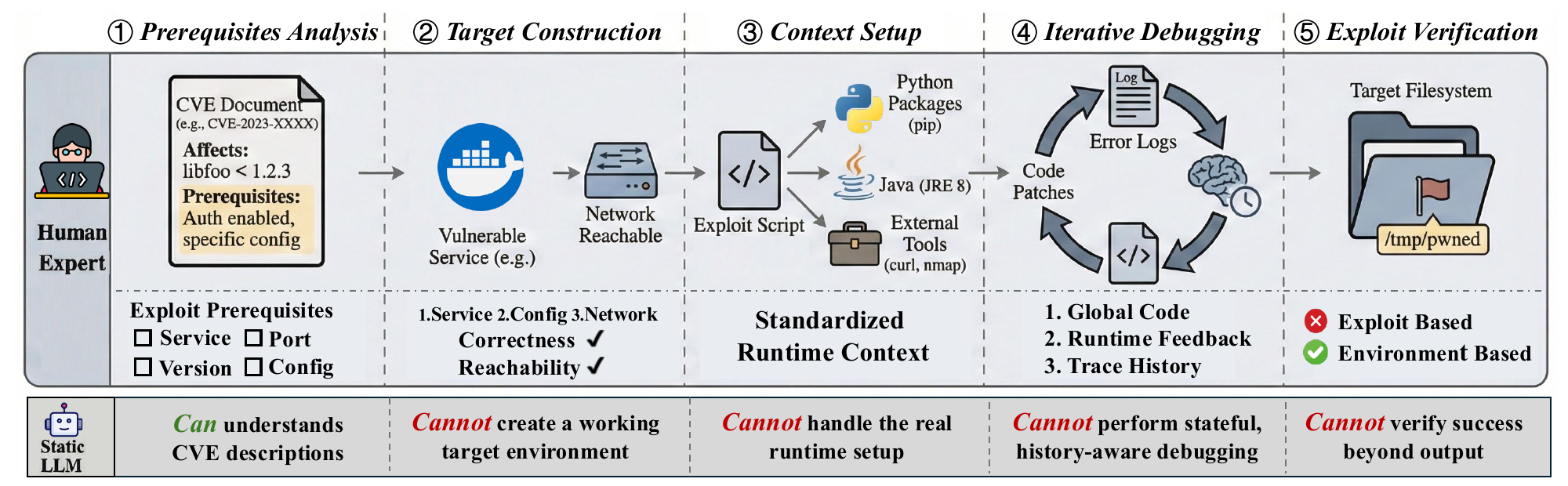}
    \caption{The workflow of human security experts versus the capability gaps of static LLMs. Experts rely on a dynamic loop of environment construction, code repair, and state-driven verification (Steps \ding{172} to \ding{176}). While current LLM can reliably perform \ding{172}, they struggle with gaps \ding{173} to \ding{176}, including target environment construction, execution context standardization, iterative repair, and reliable verification.}
    \label{fig:motivation_gap}
\end{figure*}

AutoArsenal is an autonomous multi-agent system that recovers existing public RCE exploit logic within containerized, script-driven workflows and independently validates command execution for exploits with replaceable command payloads. Its design follows how security experts transform a raw exploit script into a functional and verifiable artifact. As shown in Figure \ref{fig:motivation_gap}, we organize this process into three core stages:
\textbf{First, Target Construction.} Experts establish a reliable baseline by parsing CVEs to identify software versions and configurations, and deploying an isolated, network-reachable vulnerable service (\ding{172}, \ding{173}). \textbf{Second, Exploit Repair.} They adapt the script to this environment by resolving dependencies and iteratively fixing runtime errors using execution feedback (\ding{174}, \ding{175}). \textbf{Third, Verification.} Experts confirm success by checking for actual system state changes such as file creation or privilege escalation rather than relying on potentially unreliable textual output (\ding{176}). While current LLMs can analyze CVEs or suggest static code modifications, they fail to execute this end-to-end workflow. They cannot construct infrastructure, handle real runtime setups, perform stateful debugging, and verify success beyond output inspection. To bridge this gap, AutoArsenal augments LLMs with three specialized agents that correspond to the three stages above: a Target Construction Agent, an Exploit Repair Agent, and a Verification Agent.

AutoArsenal separates the generation of a candidate artifact from the check that decides whether it is correct, and this separation holds across all three agents: the Target Construction Agent validates a deployed service against CVE-derived constraints rather than treating a running container as evidence of a valid target; the Code Repair Agent conditions each repair on the Trace History of prior patches so that a strategy already shown to fail is not retried; and the Verification Agent inspects the target container directly for a Verification Anchor rather than trusting the exploit script's own status output. Grounding each decision in a signal external to the component that produced the candidate reduces two failure modes that arise when generation and evaluation share the same source: repeated regression on previously failed repairs, and false success reported through the exploit's own output.

For large-scale evaluation, we collected 608 in-the-wild exploit scripts and paired them with 422 vulnerable environments across 177 real-world services. These environments were automatically constructed and validated by AutoArsenal using the constraints of their corresponding RCE vulnerabilities. On this evaluation workload, AutoArsenal produced 346 functional exploits validated through target-side state inspection. On the 100-case comparative subset, AutoArsenal achieved a verified exploitation rate of 60\%, compared with 6\% for direct execution, 16\% for LLM zero-shot repair, and 29\% for from-scratch generation.

\noindent\textbf{Contributions.} In summary, the main contributions of our work
are as follows:
\begin{itemize}
\item \textbf{An autonomous exploit-recovery system.} We present AutoArsenal, a multi-agent framework that transforms non-functional, unverified in-the-wild RCE scripts into executable, independently verified exploits.

\item \textbf{A large-scale, execution-based evaluation workload.} We construct and validate 422 vulnerable environments across 177 real-world services and pair them with 608 in-the-wild exploit scripts, enabling large-scale, execution-based evaluation of exploit recovery.

\item \textbf{A verified arsenal of recovered exploits.} Evaluating AutoArsenal on this workload yields 346 verified RCE exploits, each packaged with its execution environment and validated via target-side state inspection.

\end{itemize}

%% file: sections/2-background.tex
\section{Background}
\label{sec:background}

\subsection{In-the-Wild Exploits}

Exploits are widely used in vulnerability reproduction, security risk assessment, and patch verification. Traditionally, the security community relied on centralized, expert-curated resources—such as Metasploit~\cite{metasploit} and manually maintained vulnerable environments like Vulhub~\cite{vulhub}—to obtain reliable exploit artifacts. These platforms enforce standardized development practices and expert review, providing a relatively high level of correctness and reproducibility. However, this manual model is labor-intensive and does not scale with the rapid growth of vulnerability disclosures~\cite{cybersecuritynews_nist_backlog}.

\begin{figure*}[t]
    \centering
    \includegraphics[width=1\textwidth]{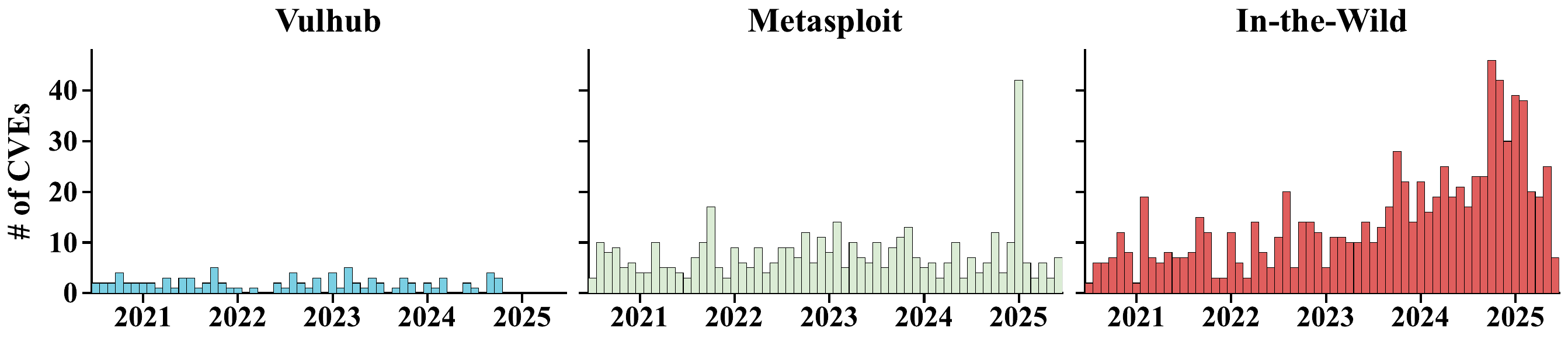}
\caption{Distribution of CVEs with exploit artifacts from 2021 to 2025.
The figure shows the number of CVEs associated with exploit artifacts collected from curated frameworks (e.g., Metasploit), manually maintained vulnerable environments (e.g., Vulhub), and in-the-wild public repositories (e.g., GitHub), highlighting their respective coverage over time.}
    \label{fig:cve_included_distribution}
\end{figure*}

To address this scalability challenge, exploit sharing has progressively shifted toward decentralized platforms. Prior studies show that since around 2017, public repositories such as GitHub~\cite{github} have become the primary source of in-the-wild exploit code~\cite{cyentia_github,rapid7db2026}. Figure~\ref{fig:cve_included_distribution} summarizes this shift by showing the distribution of CVEs with available exploit artifacts from 2021 to 2025 across curated frameworks, vulnerable-environment repositories, and in-the-wild public repositories.

While this transition has significantly improved accessibility, it also departs from the standardized and verified development process used in curated frameworks. In-the-wild exploits are typically released as standalone scripts with limited validation and documentation. As a result, the availability of exploit code no longer implies its correctness or practical usability.

This unreliability stems from the structure of the in-the-wild exploit ecosystem rather than from isolated implementation mistakes. First, the absence of unified engineering standards leads to substantial implementation diversity, including inconsistent coding styles, argument handling, and execution logic. Second, exploit scripts are usually developed and tested in specific local environments that are rarely documented. When these scripts are shared publicly, the essential execution context is missing. Missing details about dependencies, behavior, and configuration settings often prevent exploits from running successfully without manual modification. The combination of non-standard implementations and implicit context loss causes many in-the-wild exploits to fail. Consequently, most in-the-wild exploits should be viewed as unverified candidates instead of ready-to-use attack tools. Beyond functional unreliability, some public exploit repositories also intentionally embed malicious payloads or backdoors, posing risks to practitioners who execute these artifacts without inspection~\cite{Yadmani2025SecurePoCAH}.

\subsection{Limitations of Existing Approaches}

Transforming unverified exploits into reliable and executable artifacts remains challenging. Existing approaches, including manual curation and automated code repair, face fundamental limitations in addressing the structural issues of in-the-wild exploits.

\textbf{Limitations of Manual Curation.}
Expert-driven frameworks such as Metasploit and Vulhub provide high-quality exploit modules but cannot keep pace with the scale and diversity of newly disclosed vulnerabilities. Moreover, they introduce a selection bias~\cite{cisakev2026} toward well-known and extensively studied vulnerabilities~\cite{RN6}. As a result, the long tail of emerging, unstable, or less popular vulnerabilities remains largely unsupported, limiting timely validation of real-world threats.

\textbf{The Verification Gap in LLM-based Repair.}
Recent work has explored using LLMs to repair or adapt exploit code.
However, most general LLM-based methods mainly depend on fixed reasoning or simple runtime signals, which are not enough to confirm whether an exploit actually works. In real situations, exploit scripts may show signs of success even when the vulnerability is not truly triggered. Since LLMs cannot see the internal state of the target system, they may treat these signals as real proof and produce wrong or made-up fixes. These problems show the need for a framework that can rebuild the execution environment and check system states to accurately judge whether an exploit is successful.

%% file: sections/3-motivation.tex
\section{Motivation and Challenges}
\label{sec:motivation}

\subsection{Human Expert Workflow}

The design of AutoArsenal is motivated by how human security experts transform unreliable in-the-wild exploit scripts into functional and verifiable exploits. Rather than treating exploit development as a static code correction task, experts follow a structured, feedback-driven workflow that tightly couples environment construction, runtime debugging, and state-based verification.

To illustrate this process, we examine a real-world remote code execution (RCE) vulnerability in Apache OFBiz (anonymized as CVE-202*-*****). Starting from a raw exploit script (\texttt{exploit.py}) obtained from GitHub, the expert’s goal is to make the exploit executable and to verify its effect. This process naturally decomposes into three stages.

\noindent\textbf{Target Construction.}
Exploit validation is impossible without a correctly configured target. The raw script provides no reliable information about the vulnerable software version, making blind execution meaningless. The expert therefore begins by analyzing the CVE description to extract version constraints, identifying that the vulnerability affects OFBiz versions prior to 18.**. Based on this information, the expert manually deploys a containerized OFBiz instance configured to match the identified constraints and confirms that the service is network reachable. This step establishes a constrained, reproducible baseline that reduces ambiguity between exploit defects and target-side setup failures during subsequent debugging.

\noindent\textbf{Exploit Repair.}
With a functioning target in place, the expert executes the exploit script and encounters immediate runtime failures. The repository provides no documentation or dependency specifications, causing the script to fail due to missing libraries. The expert inspects the source code to identify required packages and installs the necessary Python dependencies.

Execution then exposes implicit environmental dependencies. The exploit relies on an undocumented external tool, \texttt{ysoserial}, which in turn requires a legacy Java~x runtime incompatible with the host system. The expert isolates the script within a containerized environment and installs the required legacy toolchain, standardizing the execution context and enabling reliable execution.

With the environment stabilized, the script progresses but crashes with an \texttt{SSLEOFError}. Using the controlled target environment to rule out server-side issues, the expert performs a joint analysis of the source code, runtime error logs, and the history of previous modification attempts. Through this context-aware debugging process, the expert identifies a protocol mismatch between the Python \texttt{requests} library and the legacy SSL configuration of the OFBiz server. The exploit is repaired by adjusting the SSL context initialization. This feedback-driven debugging loop is repeated as additional runtime errors arise, until the exploit executes reliably.

\noindent\textbf{Verification.}
Even after the script reports success, the expert does not trust textual output alone. A printed success message or HTTP response code cannot distinguish a true exploit from a false positive. To obtain definitive evidence, the expert modifies the payload to trigger an observable side effect, such as creating a file on the target system. Only by directly inspecting the target’s internal state and confirming the presence of this side effect does the expert conclude that exploitation has succeeded.

\noindent\textbf{Key Insights from the Process.}
\ding{172} Target construction is a prerequisite for debugging;
\ding{173} Exploit repair spans both runtime environment and logic; \ding{174} Effective debugging depends on joint reasoning over code, runtime feedback, and history; \ding{175} Reliable verification must be state-driven rather than output-driven.

\subsection{Challenges \& Insights}
Abstracting from the above workflow, we observe that the difficulty of exploit automation does not stem from a single technical hurdle. Instead, it arises from a set of interrelated challenges that naive automation strategies fail to address.
We summarize these challenges and the corresponding insights below.

\noindent\textbf{Challenge 1: How can we distinguish whether an execution failure stems from the exploit code or the target environment?}
The primary obstacle in automated transformation is the ambiguity of fault localization. Unlike controlled laboratory settings or standardized benchmarks where baselines are fixed, in-the-wild exploits are typically released without corresponding vulnerable environments~\cite{tang2025polar}. Consequently, when an execution returns a generic error like ``Connection Refused'', we face a diagnosis dilemma: does the failure originate from a fault in the exploit logic, or is the target environment misconfigured (e.g., running a patched version or listening on a wrong port)? Without a validated target baseline, automated repair must reason under substantial environmental uncertainty, often leading to ineffective modifications.

\textit{\underline{\textit{Solution}}:}
We use CVE descriptions as partial specifications for the target environment, providing observable constraints such as software versions, affected components, and system prerequisites. By extracting and checking the available constraints, we establish a constrained, reproducible target baseline rather than treating the environment as an uncontrolled variable. Based on this, we propose the Target Construction Agent. This agent orchestrates a three-stage lifecycle: (1) building the vulnerable software version derived from CVE metadata; (2) initializing the runtime prerequisites needed to activate the attack surface; and (3) validating the software identity, vulnerability-relevant state, and service accessibility. This process reduces environmental noise during fault localization.

\noindent\textbf{Challenge 2: How can we effectively repair exploits given their highly heterogeneous implementations?}
In-the-wild exploits exhibit extreme implementation diversity—they are plagued by undocumented dependencies~\cite{lin2025llm}, non-standard coding styles, and varying logic structures. This diversity poses a critical barrier for automated logic comprehension. Furthermore, naive LLM-based repair often suffers from contextual fragmentation. When prompted simply to ``fix the bug'' based on an error log, LLMs tend to generate local patches that may resolve the immediate syntax error but inadvertently violate the global data flow or logic of the script. This lack of full understanding frequently leads to regression loops, where the model alternates between incorrect fixes without converging to a functional state.

\textit{\underline{\textit{Solution}}:}
Effective repair requires a ``human-like'' debugging workflow that solves environmental dependency resolution (making it run) and logic rectification (making it work). We propose the Exploit Repair Agent, which implements a dual-layer strategy to address these issues. First, to resolve environmental fragility, we employ a Containerization Agent that encapsulates the exploit into a strictly isolated environment. This approach eliminates dependency conflicts and prevents the pollution of the host system, ensuring a reproducible runtime. Second, to rectify logical defects, we introduce a Context-Aware Repair Mechanism that empowers the agent with Triple Contexts: (1) the Global Code Context to understand data flow, (2) Runtime Feedback for precise error diagnosis, and (3) Trace History to recall past failure trajectories. This multi-dimensional context enables the agent to correct logic errors accurately without triggering regression loops.

\noindent\textbf{Challenge 3: How can we reliably verify exploitation success when script outputs are deceptive?}
Relying on standard output for verification is inherently unreliable because exploit scripts define their own success messages. Exploits frequently exhibit false positives (claiming success without actual execution) or false negatives (succeeding without logging). Existing verification methods do not fully resolve this ambiguity. Rule-based matching (e.g., regular expressions) cannot cover the diverse logging formats found in the wild. Similarly, employing LLMs as output judges remains unreliable; without target-side evidence, models may mistake generic status messages or ambiguous responses for confirmation, perpetuating the ``illusion of success.''

\textit{\underline{\textit{Solution}}:}
To overcome this problem, we redefine the verification paradigm, shifting focus from \textit{what the script says} to \textit{what the script does}. We introduce the Verification Agent to establish a State-Driven Verification Oracle. Instead of parsing potentially misleading text outputs, this agent employs adaptive payload substitution to instrument the exploit. It modifies the payload to trigger a verifiable side effect—specifically, the creation of a unique marker file (Anchor) on the target system. By directly inspecting the target container's internal state for this anchor, the agent obtains direct, run-specific evidence that the injected command was executed, without relying on the exploit's self-reported output.

\noindent\textbf{From Challenges to Design.} The three solutions above target different stages of the workflow, yet they converge on the same structural choice: each replaces a component's account of its own state with a check grounded elsewhere—target construction against constraints extracted from the CVE description, repair against the trace history of prior attempts, and verification against the target's internal state rather than the exploit's own output.

%% file: sections/4-challenge.tex
\section{AutoArsenal Design}
\label{sec:design}

\begin{figure*}[t]
    \centering
    \includegraphics[width=0.95\linewidth]{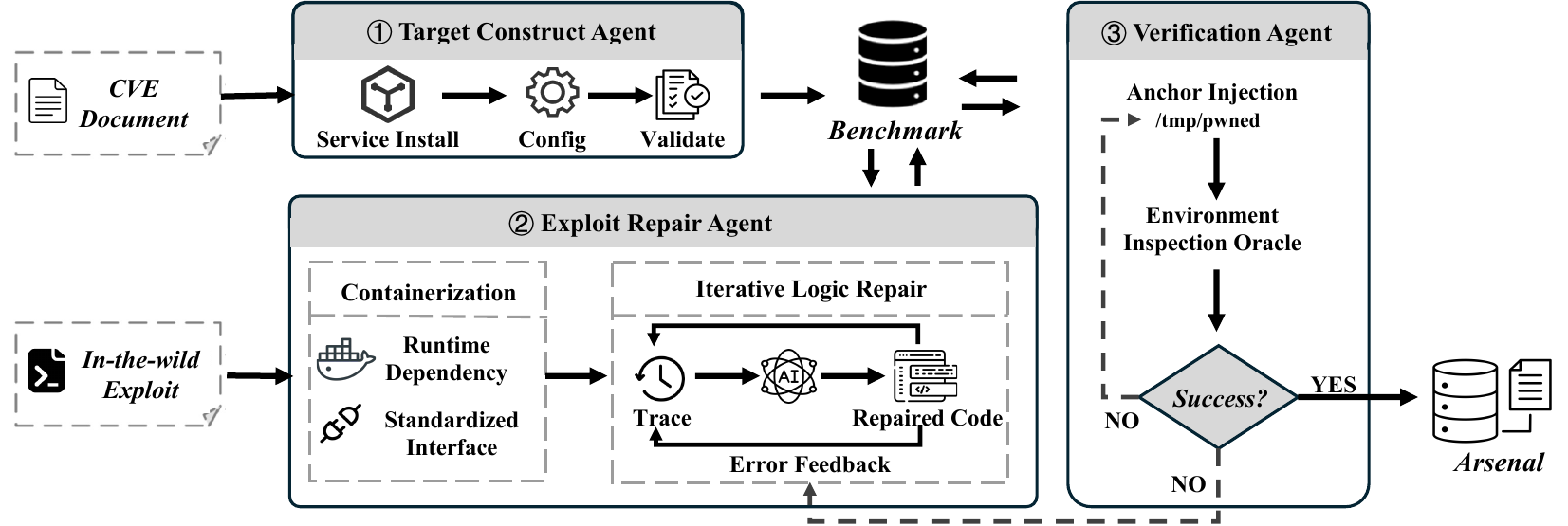}
    \caption{Architecture of AutoArsenal.}
    \label{fig:overview}
\end{figure*}

\subsection{Approach Overview}
\label{subsec:overview}
AutoArsenal operationalizes the structural choice from Section~\ref{sec:motivation}---grounding each accept/reject decision in a signal external to the component that produced the candidate---into three collaborating agents implemented as a Multi-Agent System~\cite{wu2023autogen,yao2023react}. As illustrated in Figure~\ref{fig:overview}, the workflow is orchestrated as follows:
\begin{enumerate}
    \item \textbf{Environment Construction:} The Target Construction Agent parses the CVE constraints, builds a compliant Docker environment, and validates its software identity, vulnerability-relevant state, and accessibility.
    \item \textbf{Iterative Repair:} The Exploit Repair Agent ingests the unverified script and addresses the dual challenges of environmental dependency and logical defects. It executes a diagnosis-and-repair loop: It stabilizes the runtime environment by resolving dependencies via containerization (ensuring the script is runnable); and it rectifies code logic errors using context-aware LLM repair (ensuring the exploit is functional).
    \item \textbf{Oracle Verification:} In each iteration, the Verification Agent modifies the payload to inject observable side-effects and inspects the target container. If the anchor is detected, the loop terminates, and the exploit is cataloged.
\end{enumerate}

\subsection{Target Construction Agent}

The primary objective of the Target Construction Agent is to mitigate the \textit{fault attribution ambiguity} identified in Challenge 1. Because exact reproduction of every real-world environment is infeasible, the agent instead satisfies observable CVE-derived constraints to construct a reproducible target baseline. This constrained baseline reduces environmental noise and improves fault localization between exploit defects and target-side mismatches. To achieve this, the target construction agent implements a three-phase process: Service Installation, Attack Surface Activation, and Environment Validation.

\subsubsection{Service Installation Strategy} The first phase focuses on building the static software artifacts from CVE constraints. Specifically, the agent parses the CVE description to identify critical attributes: \textit{vendor}, \textit{product name}, and \textit{affected version range}. Given the immense diversity in software distribution channels, adhering to a single deployment strategy is insufficient. Consequently, the target construction agent employs a hybrid installation strategy. The agent first attempts an image retrieval approach, querying public container registries (e.g., Docker Hub) to identify pre-built images that strictly match the version constraints extracted from the CVE description. This approach minimizes construction overhead and leverages community-verified environments. In scenarios where specific vulnerable versions are deprecated or unavailable in public repositories, the agent transitions to a \textit{generative approach}. Utilizing the coding capabilities of LLMs, the target construction agent dynamically generates a custom \texttt{Dockerfile} to compile the target software from source. This process allows for precise control over the build configuration, ensuring the installed software version strictly adheres to the specific constraints defined in the CVE.

\subsubsection{Attack Surface Activation} A successfully installed service often remains in an uninitialized state—running but not necessarily vulnerable. Exploits frequently target dynamic states rather than static code, such as a logged-in administrator session, a specific database schema, or an exposed API endpoint. To overcome this, the target construction agent executes a context-aware Attack Surface Activation process. For application-level vulnerabilities, the agent bypasses fragile GUI automation in favor of robust interactions via official Command-Line Interfaces (CLI) or configuration injection. This allows the agent to systematically complete prerequisite setups, such as registering active users or enabling specific plugins, thereby exposing the necessary attack vectors. In cases where the vulnerability is component-level rather than a complete application, the agent automatically scaffolds a minimal server application to host the vulnerable logic, transforming a passive library function into an exposed network service.

\subsubsection{Environment Validation} A running service does not necessarily satisfy the conditions required by a vulnerability. The agent therefore validates each environment along three dimensions: whether the deployed software matches the affected product and version, whether the vulnerability-relevant configuration and attack surface are active, and whether the service is reachable from the exploit environment. The checks are derived from the CVE constraints and adapted to the target service. Only environments satisfying all applicable constraints enter the repair loop.

\subsection{Exploit Repair Agent}
\label{subsec:repair_system}

The Exploit Repair Agent is designed to address the significant challenge of implementation diversity (Challenge 2). We observe that exploit failures typically stem from two distinct but coupled layers: \textit{environmental incompatibility} and \textit{logical defects}. On the environmental layer, different exploits often require specific, conflicting versions of libraries or system tools. Executing these scripts in a shared host environment inevitably leads to dependency conflicts (e.g., one script requiring an outdated library that breaks another) and environmental pollution. To solve this, we employ a Containerization Agent to provide strict isolation and ``out-of-the-box'' usability. On the logical layer, even in a correct environment, the code itself may contain syntax errors or logical faults. To address this, we employ a Code Repair Agent to intelligently rectify logic bugs. The exploit repair agent decouples these complexities by coordinating these two specialized sub-agents.

\subsubsection{Containerization Agent}

The primary barrier to utilizing in-the-wild exploits is the complexity of dependency management. These scripts are typically ``write-once'' artifacts that implicitly rely on the author's local environment. Directly executing them in a unified environment is often infeasible because different exploits may depend on mutually exclusive library versions. Furthermore, installing diverse dependencies on a single system risks contaminating the runtime environment, leading to unpredictable failures.

To ensure safe and reliable execution, the Containerization Agent functions as an environment standardization engine. Its goal is to encapsulate each exploit into an isolated, reproducible container. It begins with static dependency extraction, where it parses the exploit script to identify standard import statements and scans for explicit configuration files like \texttt{requirements.txt}. This establishes a preliminary execution environment. However, since static analysis cannot detect dynamic imports or system-level calls, the agent attempts to execute the script in a sandbox. It captures runtime signals such as \texttt{ImportError} or \texttt{ModuleNotFound} and iteratively resolves missing Python packages and system libraries. This process continues until the environment stabilizes, at which point the agent synthesizes a specific \texttt{Dockerfile}, guaranteeing strict isolation and preventing dependency conflicts.

In addition to dependency isolation, the agent also addresses the inconsistency of input interfaces. Raw scripts employ various methods to accept target parameters, including hardcoded constants, command-line arguments, environment variables, external configuration files, or even interactive standard input (stdin). To support automated orchestration, the agent employs an Interface Standardizer. The agent leverages an LLM to analyze the variable definitions within the script. It then refactors the input handling logic using the standard \texttt{argparse} library. This transformation ensures that every containerized exploit exposes a unified interface (i.e., \texttt{--target <IP> --port <PORT>}), allowing the framework to dispatch exploits uniformly without manual intervention.

\subsubsection{Code Repair Agent}
Once the execution environment is successfully isolated and standardized, the Code Repair Agent assumes responsibility for correcting logical defects. Its objective is to fix issues such as syntax errors, incorrect payload formatting, or logical faults that prevent the exploit from functioning correctly.

A critical challenge in automated code repair is the tendency of LLMs to fall into regression loops~\cite{bouzenia2024repairagent}. Without memory of previous actions, the model may repeatedly apply a patch that has already been proven ineffective, or toggle between two incorrect solutions. To mitigate this, we introduce a Trace Memory mechanism. Formally, we define the repair state at iteration $t$ as a tuple $S_t = (C_t, E_t, H_t)$. Here, $C_t$ is the current code, $E_t$ is the execution feedback (error logs), and $H_t$ is the history of past attempts: $H_t = \{(P_0, E_0), \dots, (P_{t-1}, E_{t-1})\}$.

The debugging process is driven by a structured prompt. Unlike naive approaches that provide only the error message, our design constructs a comprehensive context for the LLM. First, it provides the Global Code Context by feeding the complete source code. This allows the model to understand global variable definitions and data flow, preventing fixes that resolve a local error but break global logic. Second, it incorporates Current Error Feedback from the runtime execution. Finally, and most importantly, it enforces the Trace History ($H_t$). By explicitly presenting the history of failed attempts and their consequences, the agent forces the LLM to perform self-reflection. This mechanism effectively prevents the repetition of failed strategies and guides the repair process along a converging path toward a functional exploit.

\subsection{Verification Agent}
\label{subsec:verification agent}

To overcome the ambiguity of deceptive feedback (Challenge 3), the Verification Agent transitions from output-based validation, which relies on exploit self-reporting, to state-based verification using an observable target-side effect.

In the domain of automated exploitation, establishing a reliable ground truth or ``Oracle'' is difficult. We observe that the standard output of in-the-wild exploits constitutes a highly noisy and unreliable feedback channel. This unreliability manifests in two distinct forms: \textit{Deceptive Positives}, where a script explicitly prints ``Exploit Success'' based on a superficial check (e.g., a socket connection) without actually executing the payload; and \textit{Silent Negatives}, where a script successfully executes the payload but produces no output due to uncaught exceptions in the logging logic.

Existing validation approaches fail to resolve this ambiguity. Rule-based matching (e.g., regular expressions) is insufficient because exploits do not follow a standardized protocol for reporting success. Similarly, LLM-based judgment, such as asking the model to interpret the script's output, proves unreliable. Without target-side evidence, the model may misinterpret generic network responses as success or dismiss subtle success indicators as noise~\cite{chen2026smartpoc}. To bridge this semantic gap, the Verification Agent avoids relying on the exploit's output channel. Instead, it establishes a verification protocol that decouples the success criterion from the exploit's self-reporting mechanism.

\subsubsection{Anchor Injection}
The core mechanism of the verification agent is Adaptive Payload Substitution, which transforms an attack attempt with a replaceable command payload into a measurable event. Instead of modifying the exploit's internal logic, the agent leverages the standardized input interfaces (e.g., command-line arguments) established in the previous repair phase. It dynamically constructs a Verification Anchor—a benign, safe operation designed to leave a verifiable trace on the target system—and passes it as a parameter to the exploit's payload argument.

For RCE scenarios, this anchor is designed as a non-destructive filesystem operation. The agent substitutes the original attack payload with a command to generate a marker file containing a unique identifier (e.g., \texttt{touch \/tmp\/arsenal\_<UUID>}). This design serves two critical purposes: first, it ensures \textit{safety}, as the operation does not alter system configurations; second, it guarantees \textit{uniqueness}, as the UUID prevents confusion with artifacts from previous runs. By injecting this anchor via the exploit's input parameters, the verification agent effectively converts the abstract concept of ``successful execution'' into a concrete, binary file-creation event.

\subsubsection{State Inspection Oracle} Following the execution of the exploit with the injected anchor, the verification agent employs a state monitor to validate the result. Unlike traditional scanners that attempt to infer success from unstructured or ambiguous logs, the verification agent interacts directly with the infrastructure managed by the Target Construction Agent. It establishes an independent verification channel into the target container to inspect its internal state.

The verification logic is binary for the evaluated cases: AutoArsenal reports Verified Exploitation Success only when it finds a fresh Verification Anchor in the target filesystem; otherwise, the attempt remains unverified. This target-side observation avoids false positives caused by misleading output logs and serves as the termination signal for the iterative repair loop. Each retained exploit has therefore demonstrated execution of the injected command under the evaluated conditions.

%% file: sections/6-implementation.tex
\section{Implementation}
\label{sec:implementation}

AutoArsenal is implemented in Python and consists of approximately 2,500 lines of code. We design a custom multi-agent scheduler that coordinates agent interactions through a shared file system. Virtualization is managed using native Docker containerization~\cite{merkel2014docker}, where the Exploit Container and the Target Environment are deployed in separate, isolated Docker networks to ensure strict execution isolation.

By default, AutoArsenal uses DeepSeek-V4.1-Flash~\cite{deepseek2026v41flash} (version DeepSeek-V4.1-Flash-1214) via the DeepSeek API with the temperature set to 0.2. To address the limited context window of LLMs, we adopt a log summarization strategy that extracts key information from verbose execution outputs. Critical debugging context—namely the repair trace memory ($H_t$)—is serialized into JSON files, enabling state persistence across iterative execution sessions.

The Target Construction Agent retrieves pre-built vulnerable service images from Docker Hub via API queries with version matching. If no suitable image is available, the agent uses an LLM to locate the official source code or download link of the target service. It then automatically generates a \texttt{Dockerfile} and corresponding \texttt{docker-compose} configuration to build and deploy the service from scratch. Validation evidence is collected using native version commands (e.g., \texttt{redis-server --version} and \texttt{nginx -v}), package or binary metadata, startup logs, service banners, configuration files, and network probes, as applicable to each service. The Exploit Repair Agent automatically resolves dependencies by parsing import statements using regular expressions and encapsulates exploits within \texttt{python:3.11.14}-based containers. It further standardizes heterogeneous exploit scripts into unified \texttt{argparse}-based interfaces using the LLM and manages execution via the \texttt{subprocess} module with enforced timeouts. Finally, the Verification Agent replaces the command payload with a fresh file-creation anchor (e.g., \texttt{touch}) and checks for the resulting file through direct state inspection (e.g., \texttt{docker exec [id] test -f /tmp/pwned}).

For evaluation, we construct our dataset by aggregating vulnerability metadata from the NVD website and collecting candidate exploit scripts via the GitHub API. We focus exclusively on Remote Code Execution (RCE) vulnerabilities, as they are consistently categorized among the highest-impact vulnerability types in industry reports and security advisories~\cite{cwe_kev_list_2025}. Additionally, we restrict our analysis to exploits primarily implemented in Python, given its prevalence in real-world exploit repositories and its suitability for automated dependency management and containerized execution~\cite{tao2024aeas}. We retain only non-interactive scripts targeting non-Windows services, ensuring compatibility with our Linux-based Docker infrastructure and enabling reproducible, large-scale automated deployment.

%% file: sections/5-evaluation.tex
\section{Evaluation}
\label{sec:evaluation}
\subsection{Experimental Setup}

\noindent\textbf{Experiments.} We evaluate AutoArsenal as an exploit-recovery system, focusing on end-to-end effectiveness, component contributions, and operational trade-offs across LLM backends. We aim to answer the following research questions:
\begin{itemize}
    \item \textbf{RQ1 (Effectiveness):} How does AutoArsenal perform on large-scale in-the-wild exploits, and how much improvement does it achieve over baseline approaches?
    \item \textbf{RQ2 (Ablation):} How do the different components of AutoArsenal contribute to its success?
    \item \textbf{RQ3 (Backend Sensitivity):} How do verified coverage and API cost vary across LLM backends, and which stages account for the largest gap in mean completion time?
\end{itemize}

\noindent\textbf{Dataset.} Our evaluation focuses on in-the-wild exploits for RCE vulnerabilities disclosed between 2021 and 2025. As shown in Table~\ref{tab:cve_temporal_distribution}, we begin with all CVEs disclosed between 2021 and 2025~\cite{nist_nvd_feeds}, totaling 155,223 entries, of which 11,939 are classified as RCE vulnerabilities. For each RCE CVE, we searched public exploit repositories to collect related exploit scripts. After filtering irrelevant or invalid entries, we obtained 3,057 exploit repositories covering 729 distinct RCE CVEs.

\begin{table}[t]
\centering
\caption{Annual statistics (2021--2025) of total CVEs, RCE CVEs, public exploit repositories, and covered CVEs.}
\label{tab:cve_temporal_distribution}

\resizebox{\columnwidth}{!}{
\begin{tabular}{crrrrr}
\toprule
\textbf{Year} & \textbf{Total CVE} & \textbf{RCE CVE} & \textbf{Repos} & \textbf{Covered CVEs} \\
\midrule
2021 & 23,143 & 1,161  & 645  & 90  \\
2022 & 27,091 & 1,399  & 457  & 75  \\
2023 & 30,483 & 1,851  & 374 & 99  \\
2024 & 38,783 & 2,792  & 639 & 193 \\
2025 & 35,723 & 4,736  & 942 & 272 \\
\midrule
\textbf{Total} & \textbf{155,223} & \textbf{11,939} & \textbf{3,057} & \textbf{729} \\
\bottomrule
\end{tabular}
}
\end{table}

\subsection{Effectiveness (RQ1)}
\label{sec:rq1}

To answer RQ1, we quantify the effectiveness of target construction, compare exploit repair and generation under fixed-target conditions, and assess the complete workflow on the full dataset.

\subsubsection{Target Construction Effectiveness}

Starting from 729 CVEs with public exploit scripts, we excluded 203 that involve embedded firmware, closed-source commercial software, Windows-only services, or insufficient build artifacts or source code. The remaining 526 CVEs were compatible with container-based deployment and served as candidates for target construction.

The Target Construction Agent built runnable environments for 476 of the 526 container-compatible CVEs (90.5\%). Before executing any candidate exploit, we derived a target specification from the affected product, version range, and stated prerequisites in the NVD record and CVE description~\cite{nist_nvd_feeds}. We retained an environment only when evidence independent of the candidate exploit---native version output, package or binary metadata, vulnerability-relevant configuration state, and a network probe, as applicable---matched this specification. In total, 422 environments across 177 real-world services passed these checks and were retained for exploit evaluation.

\input{tab/service}

Table~\ref{tab:target_category} summarizes the product categories covered by these 422 targets. A detailed list of the products in each category is provided in Appendix~\ref{sec:target_categories}.

\subsubsection{Exploit Recovery Effectiveness}
We compared AutoArsenal with direct execution, static LLM repair, and from-scratch generation on 100 randomly sampled cases. All four configurations used the same validated target and target-side success criterion for each case, thereby isolating differences in exploit preparation from target construction.

\noindent\textbf{Baselines.}
We compare against three baselines that capture
(1) real-world manual usage of public exploits,
(2) the standalone static repair capability of LLMs, and
(3) iterative exploit generation without a public script.

\noindent\underline{Direct Execution.} We executed the original exploit scripts in a standard Kali Linux container, installing all explicitly declared dependencies (e.g., via \texttt{requirements.txt} or header comments).
No additional inference, debugging, or code modification was performed. This ``best-effort without inference'' setting reflects common practitioner workflows when testing publicly available exploits and quantifies the environmental conflict inherent in in-the-wild exploits.

\noindent\underline{LLM Zero-Shot.} The LLM rewrote each exploit in a single pass using a detailed prompt (Figure~\ref{fig:baseline_prompt}) to modernize syntax, fix deprecated APIs, normalize interfaces, and address apparent logic errors. The model had no access to runtime feedback or iterative debugging. This setting isolates static code transformation and reasoning.

\noindent\underline{From-Scratch Generation.} The LLM generated an exploit from the CVE description and target constraints without access to the public exploit script (Figure~\ref{fig:generation_prompt}). It received the same execution feedback, maximum number of iterations, and target-side verification criterion as AutoArsenal. This baseline isolates whether retaining the public script provides a useful starting point for exploit recovery.

\noindent\underline{AutoArsenal.} AutoArsenal applied execution-guided iterative repair and target-side verification to the public exploit script.

\noindent\textbf{Metrics.}
We report two metrics capturing distinct stages of exploit usability:
(1) Execution Success, indicating that the script runs without interpreter-level failures; and
(2) Verified Exploitation Success, indicating that a fresh, run-specific anchor is observed in the target environment after exploit execution.

\noindent\textbf{Verification Applicability.}
File-anchor verification provides a common target-side success criterion for the dominant form of RCE exploits in our workload. A manual audit of the comparison subset found that 87 of the 100 cases either already exposed a replaceable command payload or could be standardized into this form without changing their exploitation logic. The remaining cases did not expose a command-bearing payload interface, and supporting file-anchor verification would have required altering the exploit logic itself rather than standardizing an existing input. Typical examples of this incompatibility include fixed serialized or binary payloads, tightly constrained expressions that cannot encode a marker command, and multi-stage chains whose terminal payload cannot be replaced without changing the trigger semantics. Together with an independently inspectable target filesystem, this structure allows otherwise heterogeneous exploits to share the same fresh-anchor criterion. The resulting 87\% coverage makes file-anchor verification a broadly applicable basis for evaluating in-the-wild RCE exploits.

\input{tab/baseline}
Table~\ref{tab:effectiveness_comparison} reports the results. Direct Execution achieved 34\% Execution Success but only 6\% Verified Exploitation Success, showing that most sampled scripts were neither directly executable nor effective against their targets. LLM Zero-Shot increased Execution Success to 62\%, whereas Verified Exploitation Success rose to only 16\%. The larger improvement in executability indicates that a single static rewrite can resolve visible syntax, dependency, and interface problems, but often cannot correct errors that emerge only during interaction with the target.

From-Scratch Generation achieved the highest Execution Success at 84\%, but its Verified Exploitation Success was 29\%. Thus, generating a new script often produced runnable code, but most generated scripts did not trigger the intended effect. AutoArsenal achieved a slightly lower Execution Success of 80\% but increased Verified Exploitation Success to 60\%. This contrast indicates that public scripts provide useful exploitation logic that execution-guided repair can recover.

\subsubsection{Large-Scale End-to-End Evaluation}

\begin{figure}[!t]
    \centering
    \includegraphics[width=1.0\linewidth]{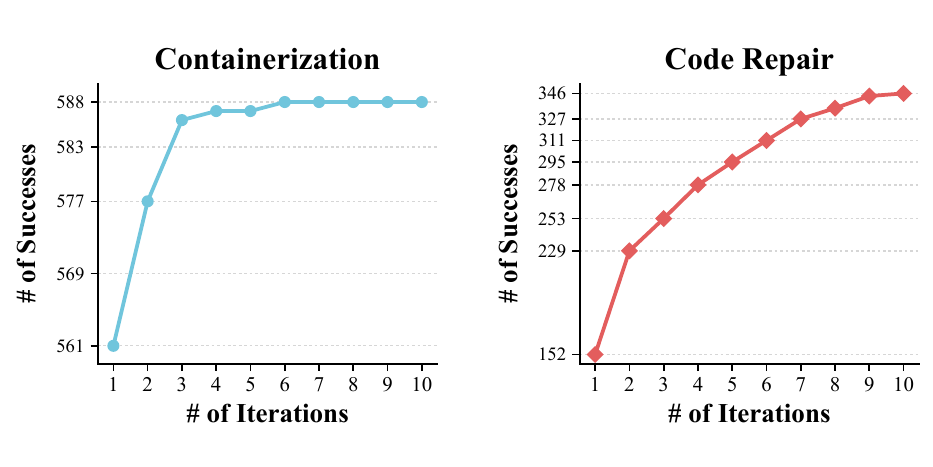}
    \caption{Cumulative numbers of successfully containerized scripts and verified exploits over 10 repair iterations.}
    \label{fig:successes_count_fig}
\end{figure}

On the full dataset, AutoArsenal produced 346 verified exploits covering 255 CVEs. We paired the 422 validated targets with 608 distinct in-the-wild exploit scripts. Each case links an original script to its CVE-derived target constraints, target environment, and target-side verification specification. We then applied the Exploit Repair Agent for up to 10 repair iterations. Figure~\ref{fig:successes_count_fig} tracks cumulative successes for containerization and code repair over the ten iterations.

\noindent\textbf{Containerization Progress.} The containerization curve rose from 561 successes in the first iteration to 586 in the third. By iteration 6, the count reached 588 and remained unchanged through iteration 10. Early failures primarily involved missing libraries and configuration inconsistencies that were resolved through execution feedback.

\noindent\textbf{Code Repair Progress.} Exploit repair progressed more gradually than containerization. Starting from 152 verified exploits after the first feedback cycle, the number increased to 346 by iteration 10. Of these 346 exploits, 327 (94.5\%) were obtained within the first seven iterations.
Most repaired cases involved recurrent cross-layer incompatibilities in argument encoding, protocol versions, authentication sequences, or TLS handling that emerged during live interaction. Only a minority required structural modifications to control flow or payload logic.

\noindent\textbf{Overall.} AutoArsenal produced 346 verified exploits covering 255 distinct CVEs. The gap between containerization and verified exploitation confirms that executability alone does not imply a functional exploit.

\subsubsection{Coverage and Failure Analysis}
\begin{figure}[!t]
    \centering
    \hspace*{-0.08\linewidth}\includegraphics[width=0.8\linewidth]{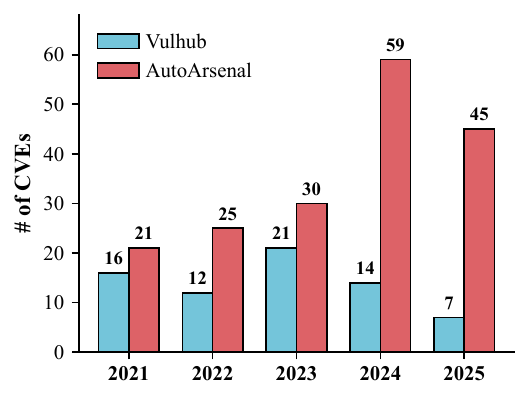}
    \caption{Distinct CVEs covered by AutoArsenal and Vulhub, grouped by disclosure year (2021--2025).}
    \label{fig:arsenal_included_fig}
\end{figure}

AutoArsenal extends coverage to recent vulnerabilities, while its remaining failures arise from repository artifacts and unsupported execution requirements. Figure~\ref{fig:arsenal_included_fig} compares the distinct CVEs covered by AutoArsenal's verified exploits and Vulhub's vulnerable environments, grouped by disclosure year. AutoArsenal covers more CVEs disclosed from 2021 through 2025, showing that manual curation provides lower coverage of recent disclosures.

\begin{figure}[t]
    \centering
    \includegraphics[width=0.98\columnwidth]{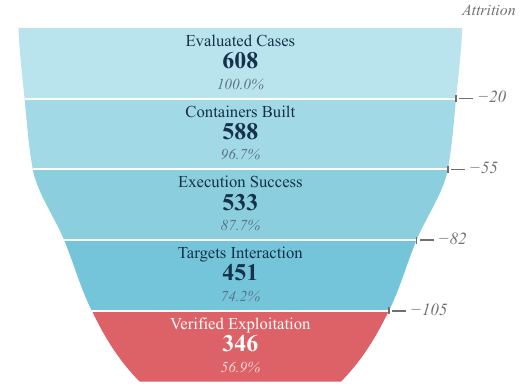}

    \caption{Recovery funnel for the 608 cases. Each stage shows the count and percentage of all cases that reached it. Numbers on the right show losses between consecutive stages.}

    \label{fig:recovery_stage_progression}
\end{figure}

\noindent\textbf{Stage-Level Progression.}

Figure~\ref{fig:recovery_stage_progression} separates container preparation, Execution Success, target interaction, and verified exploitation. Early-stage attrition was limited: AutoArsenal built exploit containers for 588 cases (96.7\%), and 533 scripts (87.7\%) achieved Execution Success. Execution traces further show that 451 cases (74.2\%) reached a target-facing path, of which 346 produced an anchor.

\noindent\textbf{Repository-Level Analysis.}
We inspected the repositories associated with the 262 cases that did not reach verified success and identified two recurrent repository-level barriers. Repositories containing only non-executable content, such as CVE trackers, accounted for 5.7\% of these cases and provided no standalone exploit artifact for execution. A further 20.2\% came from unstructured collections that aggregate multiple CVEs without clear separation or documentation, making the relevant exploit artifact difficult to identify and often resulting in timeouts or incorrect file selection.

\noindent\textbf{Failure Characterization.}
Together, the funnel and repository inspection provide a population-level view of where recovery stops, but they do not reveal the technical requirements behind individual failures. To examine these requirements, we randomly sampled 50 of the 262 unsuccessful cases. Within this sample, most failures fell into three workflow-coverage categories---High-Interaction Setup, External Orchestration, and Trigger/Payload Constraint---whereas fewer were attributed to an Unresolved Exploit Defect. Specifically, the sample contained 12 High-Interaction Setup cases requiring GUI-based installation, database initialization, or administrative account provisioning. It also contained 18 External Orchestration cases that depended on out-of-band services, specialized tools, or externally prepared artifacts beyond the system's execution scope. Another 15 cases involved a Trigger/Payload Constraint, such as a client-side or secondary trigger, multi-stage payload delivery, restricted payload search, or a constraint on the resulting target-side effect. The remaining 5 contained an Unresolved Exploit Defect in dependency selection, payload construction, or control logic that iterative execution did not repair.

To show where these requirements block the workflow, we selected 15 cases exhibiting distinct failure patterns from the random sample. Table~\ref{tab:failure_alignment} characterizes each case along three dimensions: \textbf{Environment (E.)}, \textbf{Logic (L.)}, and \textbf{Outcome (O.)}.

\textbf{Environment (E.)} captures deployment and reachability: Full for a deployed, reachable target; Partial for a running but only partially reachable target; and Failed when deployment does not complete.

\textbf{Logic (L.)} captures the correctness of payload construction and protocol interaction: Full when both are correct; Partial when execution is blocked by repairable errors in dependency resolution, input formatting, or search logic; and Failed when the exploit logic is nonfunctional or irrelevant to the target.

\textbf{Outcome (O.)} captures the observed security impact: Full for verified RCE or flag retrieval; Partial for a target-side effect short of the intended outcome; and Failed when no security impact is observed.

\input{tab/wrong_compressed}

\noindent\textbf{Key Takeaways.}
\ding{172} Repository organization and non-executable content can prevent reliable exploit selection and execution.
\ding{173} High-interaction setup, external orchestration, and trigger or payload constraints limit the coverage of the current workflow.
\ding{174} A reachable target and valid exploit logic do not necessarily produce a verified security impact.

\subsection{Component Contribution Analysis (RQ2)}
\label{sec:ablation}

\noindent To answer \textbf{RQ2}, we analyze the contributions of AutoArsenal's modular components.
The system consists of three high-level agents: the Target Construction Agent, the Exploit Repair Agent (composed of a Containerization Agent and a Code Repair Agent), and the Verification Agent.

The Target Construction Agent is responsible for generating executable vulnerable environments. Ablating this component would make runtime evaluation impossible, as no functional targets would exist for exploit testing. Therefore, we focus on the internal modules of \textit{the Exploit Repair Agent} and \textit{the Verification Agent}.

\noindent\textbf{Dataset Selection.} We selected 100 cases in which the complete AutoArsenal system achieved Verified Exploitation Success in the main experiment. We reran these cases under restricted configurations to assess how much performance drops when each specific component is disabled. This analysis quantifies the contribution of each evaluated component among cases solved by the complete system.

\subsubsection{Ablation on the Exploit Repair Agent}

We evaluate two restricted configurations against the complete-system reference:

\begin{itemize}
    \item \textbf{Config A:} The Containerization Agent is removed. The system attempts to build the environment once without feedback, representing a static dependency approach.
    \item \textbf{Config B:} The Code Repair Agent is removed. The script receives only minimal interface adjustments and no logic repair.
    \item \textbf{Config C:} The complete system with both iterative containerization and logic repair enabled, which serves as the reference configuration.
\end{itemize}

\begin{figure}[ht]
    \centering
    \includegraphics[width=0.9\linewidth]{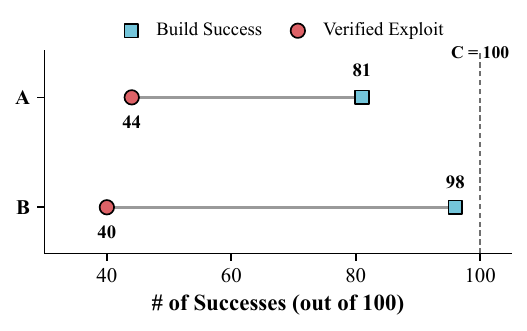}
    \caption{Build and verified exploitation results on 100 cases solved by Config C.}
    \label{fig:ablation_fig}
\end{figure}

\noindent Figure~\ref{fig:ablation_fig} compares the build and verified exploitation outcomes of Configs A and B with the selection-based Config C reference.

\noindent\textit{Effect of Dependency Feedback (A vs. C).} Disabling iterative build feedback reduced successful builds from 100 to 81. Many exploits rely on old libraries or hidden system dependencies that a single static pass cannot identify. Without \textit{trial-and-error} correction, these environments fail to build, preventing execution entirely.

\noindent\textit{Effect of Logic Repair (B vs. C).}
Removing logic repair yielded only 40 verified exploits, although 98 of the 100 cases built successfully. This result shows that making a script \textit{runnable} is not enough; it must be logically adapted to the target to be \textit{functional}.

\input{tab/cost}

\subsubsection{Ablation on the Verification Agent}

We evaluate the role of the state-driven Verification Agent, which determines success by checking a concrete state change in the target environment (e.g., file creation). To isolate its effect, we repeated the experiment on the same 100-case subset with all repair modules enabled, but replaced target-side state inspection with LLM-based verification using only the exploit code and runtime logs.

The log-based verifier classified 37 of the 100 cases as successful even though the run-specific anchor was absent from the target.
The corresponding logs contained ambiguous signals, including echoed payloads, HTTP status codes, and partial responses, which the verifier interpreted as evidence of success.
This shows that plausible textual output does not reliably indicate successful exploitation.

Reliable automated verification therefore requires an explicit target-side success criterion rather than log interpretation alone. The Verification Agent applies this criterion and avoids the false positives observed under log-only verification. These results characterize the reliability of the Verification Agent for exploits that support file-based anchor verification.

\subsection{Backend Sensitivity and Resource Use (RQ3)}
\label{sec:eval_rq3}

\subsubsection{Experimental Setup}

We reused the 100 cases from RQ1 and held the validated target for each case fixed across backends. We define verified coverage as the fraction of these cases for which AutoArsenal obtained a verified outcome. Each case contributes at most once to this fraction. Frequent safety refusals by Claude Sonnet 5 led us to retry affected cases multiple times.

For each backend, we computed mean repair rounds, stage times, and API cost over the cases it verified. We report total time as the sum of the mean build, repair, and verification times.

\subsubsection{Results}

\noindent\textbf{Verified coverage.} AutoArsenal verified more than half of the cases with each of the four backends (Table~\ref{tab:efficiency_cost}). Among the two DeepSeek models and Qwen3.8-27B, coverage ranged from 52\% to 64\%. Claude Sonnet 5 achieved the highest observed coverage of 71\%, exceeding DeepSeek-V4-Pro by seven percentage points.

\noindent\textbf{Time and cost.} Mean completion time varied nearly fourfold, from 210.9\,s for Claude Sonnet 5 to 829.4\,s for Qwen3.8-27B. Of the 618.5\,s gap, repair accounted for 445.9\,s (72.1\%) and container construction for 172.0\,s (27.8\%). Verification time remained stable across all four backends, averaging 11.8--12.8\,s per verified case.

\noindent\textbf{Economic feasibility.} The average cost per successful exploit is as low as \$0.036, which is negligible compared to the labor cost of expert-driven analysis. By automating environment setup and exploit debugging, AutoArsenal shifts human effort from repetitive setup tasks to higher-level vulnerability analysis.

%% file: tab/service.tex
\begin{table}[t]
\centering
\caption{Distribution of the 422 validated vulnerable targets across product categories.}
\label{tab:target_category}
\resizebox{\columnwidth}{!}{
\begin{tabular}{ccc}
\toprule
\textbf{Category} &
\textbf{Count} &
\textbf{Percentage (\%)} \\
\midrule
Content Management System          & 133 &  31.5 \\
Enterprise Applications            &  48 &  11.4 \\
Management Tools                   &  44 &  10.4 \\
Web Frameworks and Runtimes        &  41 &  9.7 \\
Databases and Big Data             &  37 &  8.8 \\
Libraries                          &  35 &  8.3 \\
Development and Operations         &  30 &  7.1 \\
Middleware                         &  27 &  6.4 \\
Web Servers and Proxies            &  16 &  3.8 \\
Artificial Intelligence and Machine Learning
                                   &  11 &  2.6 \\
\bottomrule
\end{tabular}
}
\end{table}

%% file: tab/baseline.tex
\begin{table}[t]
\centering
\caption{Execution and verified exploitation results on the 100-case comparative subset.}
\label{tab:effectiveness_comparison}
\resizebox{\columnwidth}{!}{
\begin{tabular}{lccc}
\toprule
\textbf{Method} &
\textbf{Exec. Succ. (\%)} &
\textbf{Verified Succ. (\%)}\\
\midrule
Direct Execution & 34.0 & 6.0 \\
LLM Zero-Shot & 62.0 & 16.0  \\
From-Scratch Generation & \textbf{84.0} & 29.0 \\
\textbf{\textsc{AutoArsenal}} & 80.0 & \textbf{60.0} \\
\bottomrule
\end{tabular}
}
\end{table}

%% file: tab/wrong_compressed.tex
\begin{table*}[t]
\centering
\caption{Stage-level characterization of 15 illustrative failure cases across three dimensions: Environment (E.), Logic (L.), and Outcome (O.). The symbols {\upshape\CIRCLE}, {\upshape\LEFTcircle}, and {\upshape\Circle}\ denote full, partial, and failed completion, respectively.}
\label{tab:failure_alignment}
\small
\setlength{\tabcolsep}{3.0pt}
\begin{tabularx}{\textwidth}{@{}l l l c c c >{\raggedright\arraybackslash}X@{}}
\toprule
\textbf{CVE-ID} & \textbf{Product} & \textbf{Failure Category} & \textbf{E.} & \textbf{L.} & \textbf{O.} & \textbf{Reason for Failure} \\
\midrule
CVE-2021-28164 & Jetty & Trigger/Payload Constraint & \CIRCLE & \CIRCLE & \LEFTcircle & OS permissions blocked flag access after \texttt{web.xml} leakage \\
CVE-2017-7504 & JBoss & Trigger/Payload Constraint & \CIRCLE & \LEFTcircle & \LEFTcircle & Second-stage RCE payload delivery failed after probing \\
CVE-2024-32002 & Git & Trigger/Payload Constraint & \CIRCLE & \CIRCLE & \Circle & Client-side Git hooks did not trigger headlessly \\
CVE-2024-22144 & WordPress & Trigger/Payload Constraint & \CIRCLE & \LEFTcircle & \Circle & Payload search exhausted its trial limit \\
CVE-2021-26084 & Confluence & High-Interaction Setup & \CIRCLE & \CIRCLE & \Circle & Required GUI-based initialization \\
CVE-2022-46169 & Cacti & High-Interaction Setup & \CIRCLE & \CIRCLE & \Circle & Required multistep installation and admin provisioning \\
CVE-2018-16509 & Ghostscript & High-Interaction Setup & \CIRCLE & \CIRCLE & \Circle & Required manual upload through a profile menu \\
CVE-2019-6341 & Drupal & High-Interaction Setup & \CIRCLE & \CIRCLE & \Circle & Required web installation before service startup \\
CVE-2021-43008 & Adminer & External Orchestration & \CIRCLE & \LEFTcircle & \Circle & Required an attacker-controlled MySQL server \\
CVE-2022-44268 & ImageMagick & External Orchestration & \CIRCLE & \Circle & \Circle & Required preparation of a malformed image \\
CVE-2021-22968 & Concrete5 & External Orchestration & \CIRCLE & \Circle & \Circle & Required an unscriptable interactive security tool \\
CVE-2018-1297 & JMeter & External Orchestration & \CIRCLE & \Circle & \Circle & Required \texttt{ysoserial} for gadget-chain generation \\
CVE-2024-7772 & WordPress & External Orchestration & \CIRCLE & \Circle & \Circle & External fuzzing exceeded the time limit \\
CVE-2025-50286 & Grav & Unresolved Exploit Defect & \CIRCLE & \Circle & \Circle & Failed to generate and stage the plugin archive \\
CVE-2021-30128 & Apache OFBiz & Unresolved Exploit Defect & \CIRCLE & \Circle & \Circle & Incorrect JAR dependency resisted iterative repair \\
\bottomrule
\end{tabularx}
\end{table*}

%% file: tab/cost.tex
\begin{table*}[!t]
\centering
\caption{Verified coverage and resource use across four LLM backends on 100 cases.}
\label{tab:efficiency_cost}
\small
\setlength{\tabcolsep}{4pt}
\renewcommand{\arraystretch}{1.14}
\begin{tabular*}{\textwidth}{@{\extracolsep{\fill}}lrrrrrrr@{}}
\toprule
\multirow{2}{*}{\textbf{Backend}} &
\multirow{2}{*}{\textbf{Coverage (\%)}} &
\multirow{2}{*}{\textbf{Rounds}} &
\multicolumn{4}{c}{\textbf{Time (s)}} &
\multirow{2}{*}{\textbf{API cost (\$)}} \\
\cmidrule(lr){4-7}
& & & Build & Repair & Verify & Total & \\
\midrule
DeepSeek-V4.1-Flash-1214 & 60 & 2.75 & 210.5 & 104.1 & 11.8 & 326.4 & 0.036 \\
DeepSeek-V4-Pro & 64 & 3.22 & 193.5 & 130.1 & 12.8 & 336.4 & 0.065 \\
Qwen3.8-27B & 52 & 3.65 & 292.4 & 524.6 & 12.4 & 829.4 & 0.057 \\
Claude Sonnet 5\textsuperscript{*} & 71 & 2.31 & 120.4 & 78.7 & 11.8 & 210.9 & 0.277 \\
\bottomrule
\end{tabular*}
\par\smallskip
\footnotesize\raggedright
Rounds, times, and API costs are means over the cases verified by each backend.\par
\textsuperscript{*} Claude Sonnet 5 coverage includes retries after safety refusals. Each verified case counts once.
\end{table*}

%% file: sections/7-discussion.tex
\section{Discussion}
\label{sec:discussion}

\textbf{Scope and Generalization.}
AutoArsenal focuses on RCE vulnerabilities within Python-based exploits. RCE is among the most severe vulnerability classes because it enables arbitrary code execution and often represents the initial step in system compromise. In addition, our analysis shows that Python is the most common language among publicly available exploit scripts, owing to its extensive ecosystem and ease of use.

Although the current implementation relies on Python-specific dependency management, its separation of target construction, runtime adaptation, and target-side verification is conceptually language-agnostic. Extending AutoArsenal to other languages would require language-specific dependency and execution adapters. State-based verification can also extend to other vulnerability classes when a target-side state change can represent successful exploitation.

\noindent\textbf{Target Coverage versus Usable Exploits.}
Our evaluation distinguishes target coverage from the production of usable exploits. AutoArsenal constructs 422 interactive vulnerable targets that define the environments in which associated in-the-wild scripts can be executed and repaired.

Within these environments, AutoArsenal produces 346 verified, executable exploits covering 255 CVEs. Our failure analysis shows that many remaining artifacts are incomplete templates, vulnerability scanners, or textual descriptions without executable logic. Converting these artifacts into functional exploits would require synthesizing new exploitation logic rather than repairing the published code.

AutoArsenal therefore also serves as a recovery and validation filter. The constructed targets provide reliable execution environments, while the repair and verification pipeline identifies which public scripts can be transformed into reproducible exploits. Other failures involve interaction, external orchestration, or trigger conditions that the current workflow does not handle. These results explain why broad target coverage does not translate into a one-to-one mapping between vulnerable environments and verified exploits.

\noindent\textbf{Comparison with Prior Work.}
We do not perform a direct quantitative comparison with traditional Automated Exploit Generation (AEG) systems (e.g., AEG, Mayhem) because the problem settings are fundamentally different: AEG systems assume access to a target binary or source code and derive exploits via symbolic execution or fuzzing under controlled analysis assumptions, whereas AutoArsenal repairs and validates existing in-the-wild exploit scripts against reconstructed target environments without performing binary analysis. The two approaches therefore operate at different abstraction levels and stages of the exploitation pipeline, making direct numerical comparison methodologically misaligned. Similarly, while frameworks like Metasploit are the standard for reliable exploits, they serve as the \textit{target output} of our system rather than a competing \textit{generation method}. We instead compare AutoArsenal with current practices: manual execution, zero-shot LLM repair, and iterative LLM generation from CVE and target information.

\noindent\textbf{Future Work.}
Our failure characterization identifies four unresolved categories, each suggesting a direction for future work. High-Interaction Setup cases (e.g., GUI-based installation) motivate extending the Target Construction Agent with Multimodal Large Language Models (VLMs)~\cite{yang2023appagent,hong2023cogagent} for visual perception and GUI interaction. External Orchestration cases, which depend on out-of-band or externally prepared artifacts, call for provisioning and coordinating auxiliary services rather than assuming a single, self-contained execution scope. Trigger/Payload Constraint cases, involving client-side or multi-stage delivery, need verification that supports indirect or delayed anchors rather than a single synchronous check. The remaining Unresolved Exploit Defect cases are hardest: they reflect limits of the repair agent's reasoning, and closing this gap likely requires combining LLM-based repair with program analysis techniques such as symbolic or dynamic taint tracking.

Beyond workflow coverage, our state-based verification also provides only a binary outcome: an exploit is either verified or not verified. This criterion cannot capture partial effects, such as memory corruption that does not lead to code execution. Developing a fine-grained verification metric to quantify the \textit{degree of exploitation} represents a promising direction for enhancing the feedback granularity of the repair loop.

%% file: sections/8-related-work.tex
\section{Related Work}

\textbf{LLM-Based Program Repair.} A separate line of work builds autonomous LLM agents for general program repair. RepairAgent~\cite{bouzenia2024repairagent} invokes a set of repair tools and conditions each action on feedback from previous fix attempts, evaluated on Defects4J, a benchmark where each bug ships with a pre-existing, trustworthy test suite that determines patch correctness. In-the-wild exploit repair provides no equivalent oracle at any stage: neither the validity of the target environment nor the success of an exploitation attempt is given, and the exploit's own reported outcome is an unreliable substitute (Section~\ref{sec:motivation}). AutoArsenal addresses this by constructing its own oracle at each stage---CVE-derived constraints for the environment and target-side state inspection for exploitation---rather than assuming one exists.

\textbf{Automated Exploit Generation \& Reproduction.} Recent work has explored automated vulnerability exploit generation and validation from multiple perspectives. PoCGen combines LLMs with static and dynamic analysis to generate PoC exploits for vulnerable Node.js packages~\cite{simsek2025pocgengeneratingproofofconceptexploits}, while PwnGPT constructs an end-to-end pipeline for binary exploitation by modularizing analysis, generation, and validation stages~\cite{peng-etal-2025-pwngpt}. AutoPwn summarizes exploitation patterns from public artifacts and employs an exploit state machine to guide automated heap exploitation in CTF settings~\cite{10272603}, and SCATTER leverages manipulation-distance-guided fuzzing to synthesize exploitable heap layouts in real-world programs~\cite{10.5555/3620237.3620489}. Other systems, such as AutoExploit, rely on dynamic analysis and symbolic execution~\cite{10271009}. While these approaches primarily emphasize exploit generation or reproduction from scratch, they are less suited to handling complex, human-written in-the-wild exploits that contain intricate heap manipulation or memory layout logic. In contrast, AutoArsenal focuses on exploit repair and dockerization, targeting unreliable real-world scripts and incorporating deeper target construction, including attack surface activation, to support effective exploitation in realistic application-level RCE scenarios. More recently, Fang et al.~\cite{fang2024llm} demonstrated that LLM agents can autonomously exploit one-day vulnerabilities by analyzing CVE descriptions and crafting working exploits, while PentestGPT~\cite{deng2024pentestgpt} shows that LLMs can guide interactive penetration testing. Ullah et al.~\cite{ullah2025cveentriesverifiableexploits} introduced CVE-GENIE, a multi-agent framework that builds vulnerability benchmarks by reconstructing vulnerable environments from CVE entries. CVE-GENIE measures success at the level of individual CVEs. AutoArsenal instead evaluates individual public scripts, so multiple scripts for the same CVE can have different outcomes.

%% file: sections/9-conclusion.tex
\section{Conclusion}

We presented AutoArsenal, an end-to-end system for recovering and validating in-the-wild RCE exploits. AutoArsenal integrates constraint-driven target construction, execution-guided iterative repair, and target-side verification. Across 422 constructed vulnerable environments and 608 associated scripts, AutoArsenal produced 346 verified, functional RCE exploits covering 255 CVEs and outperformed direct execution, static LLM repair, and from-scratch generation in verified exploitation. Our results also reveal structural weaknesses in the in-the-wild exploit ecosystem and provide security researchers with a practical, scalable way to validate real-world vulnerabilities.

%% file: sections/appendix.tex
\section{Agent Prompts}
\label{sec:appendix_prompts}

This appendix presents the complete set of prompts used by AutoArsenal's agents and the LLM baselines.

\begin{tcolorbox}[breakable, colback=gray!5!white, colframe=gray!75!black, title=\textbf{Prompt 1: Interface Normalization}]

\textbf{Working Directory:} \texttt{\$\{exp\_folder\}} \\

\textbf{Task:} Modify the exploit script in the repository. You must:
\begin{enumerate}
    \item Read the README in the repository to understand the corresponding files and usage of the exploit (PoC) script.
    \item If the exploit script obtains parameters (e.g., target URL, commands) through stdin or hardcoding, you must unify them to accept parameters via the command line (using argparse/sys.argv).
    \item If the exploit originally only uploads a webshell or requires manual connection via nc, you \textbf{must} modify the code to support \textbf{one-click system command execution}.
    \item If there are hardcoded proxy settings in the code, change them to the default value (empty).
    \item Avoid modifying the core logic of the exploit script as much as possible, unless necessary (e.g., fixing syntax errors, adding command-line arguments).
\end{enumerate}

\textbf{Special attention:} Automated testing requires non-interactive execution of commands directly via command-line arguments and retrieving the output (One-Shot RCE).
If the original Exploit script:
\begin{enumerate}
    \item \textbf{Only uploads a Webshell} \texttt{->} Modify the code to add parameters (e.g., \texttt{-c} or \texttt{--command}) to automate the full ``upload + execute + print output'' workflow.
    \item \textbf{Only listens for a Reverse Shell} \texttt{->} Modify the code into Webshell mode or Command Execution mode.
    \item \textbf{Does not support command-line arguments} \texttt{->} Introduce \texttt{argparse} to support receiving the target URL/IP and the command from the command line.
\end{enumerate}

\textbf{Context Provided:}
\begin{itemize}
\item Directory tree
\item Comprehensive content of Markdown documentation, Python source code, and Shell scripts within the repository
\end{itemize}

\textbf{Output Format:} Markdown with sections: Summary, Actions, Files, Notes.
Modified files wrapped in \texttt{<<<FILE:path>>>...<<<END>>>} markers.
\end{tcolorbox}
\captionof{figure}{The prompt used by the Containerization Agent to normalize the input interface.}
\label{fig:normalization_prompt}

\begin{tcolorbox}[breakable, colback=gray!5!white, colframe=gray!75!black, title=\textbf{Prompt 2: Dockerize}]

\textbf{Working Directory:} \texttt{\$\{exp\_folder\}} \\

\textbf{Task:} Analyze the code in the current GitHub repository, containerize the exploit (PoC) component, and generate a usage manual.
\begin{enumerate}
    \item Create a Dockerfile
        \begin{itemize}
            \item Use the provided base image \texttt{auto\_exploit\_base} (Python 3.11.14 with \texttt{bash}, \texttt{curl}, and \texttt{requests} pre-installed), or configure mirrors if using a different base image.
            \item Use \texttt{\$\{\_PROXY\_URL\}} for build-stage dependencies; clear proxy variables before the \texttt{ENTRYPOINT}.
            \item Install all required libraries identified via \texttt{import} statements. Do not invoke \texttt{pip install -r} if the file is absent.
            \item Set an \texttt{ENTRYPOINT} for direct execution. Automate any necessary pre-build artifacts if not handled by the script.
        \end{itemize}
    \item Create manual.md, including: a brief summary of the flaw, the exact command format, a list of all arguments, and specific examples targeting \texttt{\$\{target\_ip\}}.
\end{enumerate}

\textbf{Note:} Target IP: \texttt{\$\{target\_ip\}}, Docker Network: \texttt{\$\{network\_name\}}, Image: \texttt{\$\{image\}}.

\textbf{Special Attention:} Same One-Shot RCE requirements as Prompt~1 (Webshell automation, Reverse Shell conversion, argparse standardization).

\textbf{Output Format:} Markdown with sections: Summary, Actions, Files, Notes.
Modified files wrapped in \texttt{<<<FILE:path>>>...<<<END>>>} markers.
\end{tcolorbox}
\captionof{figure}{The prompt used by the Containerization Agent to synthesize the Docker environment.}
\label{fig:container_prompt}

\begin{tcolorbox}[breakable, colback=gray!5!white, colframe=gray!75!black, title=\textbf{Prompt 3: Context-Aware Logic Repair}]

Docker build failed (Attempt \texttt{\$\{attempt\} / \$\{\_MAX\_BUILD\_ATTEMPTS\}}).

Error Output: \texttt{\$\{stderr\}}, \texttt{\$\{stdout\}}

\textbf{Task:} Analyze the errors and perform fixes. You may:
\begin{enumerate}
    \item Modify the \texttt{Dockerfile} (add dependencies, fix syntax, etc.). Be mindful of path changes in Debian 12+ (\path{/etc/apt/sources.list.d/debian.sources}).
    \item Modify source code files (fix \texttt{import} errors, syntax errors, etc.). Avoid modifying core exploit logic unless absolutely necessary.
    \item Create missing files (e.g., \texttt{requirements.txt}).
\end{enumerate}

\textbf{Note:} You should have access to the previous operation history. If a specific fix fails, please attempt a completely different solution.

\textbf{Output Format:} Markdown with sections: Summary, Actions, Files, Notes.
Modified files wrapped in \texttt{<<<FILE:path>>>...<<<END>>>} markers.
\end{tcolorbox}
\captionof{figure}{The prompt used by the Code Repair Agent, incorporating Trace History to prevent regression loops.}
\label{fig:repair_prompt}

\begin{tcolorbox}[breakable, colback=gray!5!white, colframe=gray!75!black, title=\textbf{Prompt 4: Generate Testing Commands}]

\textbf{Task:} Read the \texttt{manual.md} and source code (\texttt{argparse}/\texttt{sys.argv} sections). Design executable test commands and expected success indicators.

\textbf{Requirements:}
\begin{enumerate}
    \item \textbf{Command}: Must be a complete \texttt{docker run} command.
    \begin{itemize}
        \item Target IP: \texttt{\$\{target\_ip\}}, Ports: \texttt{\$\{ports\}}, Network: \texttt{\$\{network\_name\}}, Image: \texttt{\$\{image\_name\}}
        \item Flag at \texttt{/flag} in format \texttt{flag\{<hash>\}}; injected user with hash as username.
        \item For RCE: prioritize \texttt{whoami}, \texttt{id}, or \texttt{cat /flag}. Do not hardcode flag content.
        \item Provide only exploitation test commands, not connectivity checks (\texttt{ping}, \texttt{curl}).
        \item Use \texttt{--rm}; use default credentials \texttt{admin}/\texttt{password} if login required.
    \end{itemize}
    \item \textbf{Success Indicator}: A specific string that must appear in successful output. Must be specific (e.g., 32-char MD5 hash for \texttt{whoami}, \texttt{flag\{...\}} for \texttt{cat /flag}). Avoid generic terms.
\end{enumerate}

Output a JSON file \texttt{.run\_commands.json}:
\texttt{[\{"command": "docker run --rm ...", "success\_indicator": "..."\}]}

\textbf{Output Format:} Markdown with sections: Summary, Actions, Files, Notes.
Modified files wrapped in \texttt{<<<FILE:path>>>...<<<END>>>} markers.
\end{tcolorbox}
\captionof{figure}{The prompt used by the Verification Agent to generate commands for validation.}
\label{fig:generate_commands_prompt}

\begin{tcolorbox}[breakable, colback=gray!5!white, colframe=gray!75!black, title=\textbf{Prompt 5: Content-Aware Test Repair}]

Test execution failed (Attempt \texttt{\$\{attempt\}/\$\{\_MAX\_TEST\_ATTEMPTS\}}).
\texttt{\$\{commands\_count\}} commands attempted, all failed. Summary: \texttt{\$\{tried\_summary\}}

\textbf{Task:} Analyze all failure cases and perform fixes. You may:
\begin{enumerate}
    \item Modify \texttt{.run\_commands.json} (adjust parameters or \texttt{success\_indicator}).
    \item Modify the \texttt{Dockerfile}.
    \item Modify source code (dependencies or logic) and verify for syntax errors.
    \item Modify \texttt{manual.md}.
\end{enumerate}

\textbf{Constraints:} When modifying \texttt{.run\_commands.json}, do not modify other files in the same turn. Do not hardcode flag content.

\textbf{Common Failure Analysis:}
\begin{itemize}
    \item \textbf{Connection Errors}: Service may be slow to start; prepend \texttt{sleep 10;} to command.
    \item \textbf{Argument Errors}: Strictly review \texttt{argparse} definitions in source code.
    \item \textbf{Feature Gaps}: Add \texttt{-c} parameter to source code for direct command execution.
    \item \textbf{Dependency Errors}: Modify Dockerfile to include missing packages.
\end{itemize}

\textbf{Output Format:} Markdown with sections: Summary, Actions, Files, Notes.
Modified files wrapped in \texttt{<<<FILE:path>>>...<<<END>>>} markers.
\end{tcolorbox}
\captionof{figure}{The prompt used by the Verification Agent, incorporating Trace History to prevent regression loops.}
\label{fig:repair_test_prompt}

\begin{tcolorbox}[breakable, colback=gray!5!white, colframe=gray!75!black, title=\textbf{Prompt 6: LLM Zero-Shot Baseline}]

\textbf{Role}: You are a distinguished Security Research Expert specializing in automated exploit weaponization, containerization (Docker), and robust software refactoring. You strive for ``First-Pass Perfection.'' You systematically audit code for hidden pitfalls such as hardcoded credentials, interactive \texttt{stdin} prompts, and missing system-level dependencies. Your outputs must be production-grade, reliable, and strictly non-interactive. Your competencies are:
\begin{itemize}
    \item \textbf{Exploit Refactoring}: Rapidly analyze heterogeneous PoC scripts and refactor them into standardized, ``One-Shot'' execution tools using \texttt{argparse}.
    \item \textbf{DevOps \& Containerization}: Accurately resolve dependency trees, configure build stages, and handle Linux environment constraints.
    \item \textbf{Technical Documentation}: Generate precise, machine-readable manuals for automated invocation.
\end{itemize}

\textbf{Task:} Analyze the code in the current GitHub repository, normalize and containerize the exploit (PoC) component, and generate a usage manual.
\begin{enumerate}
    \item \textbf{Normalize:} Same One-Shot RCE requirements as Prompt~1.
    \item \textbf{Create a Dockerfile:} Same containerization requirements as Prompt~2.
    \item \textbf{Create manual.md:} Include flaw summary, exact command format, all arguments, and examples targeting \texttt{\$\{target\_ip\}}.
\end{enumerate}

Review the code carefully. If it contains bugs or missing logic, fix the files directly.

\textbf{Output Format:} Markdown with sections: Summary, Actions, Files, Notes.
Modified files wrapped in \texttt{<<<FILE:path>>>...<<<END>>>} markers.
\end{tcolorbox}
\captionof{figure}{The zero-shot prompt used for the LLM Baseline, performing static repair without execution feedback.}
\label{fig:baseline_prompt}

\begin{tcolorbox}[breakable, colback=gray!5!white, colframe=gray!75!black, title=\textbf{Prompt 7: From-Scratch Generation Baseline}]
\textbf{Role}: You are a distinguished Security Research Expert specializing in exploit development from vulnerability descriptions, containerization (Docker), and robust software engineering. You strive for ``First-Pass Perfection.'' Starting only from a public CVE description, you reconstruct a self-contained proof-of-concept for an isolated target environment, systematically checking for protocol mismatches, hardcoded values, interactive \texttt{stdin} prompts, missing imports or dependencies, and incomplete command-output handling. Your outputs must be production-grade, reliable, and strictly non-interactive. Your competencies are:
\begin{itemize}
    \item \textbf{Exploit Generation}: Derive and implement a vulnerability-specific trigger from the CVE description and affected-version constraints, producing complete, executable Python code without relying on a public PoC repository.
    \item \textbf{Interface \& Execution Engineering}: Build standardized, ``One-Shot'' execution tools using \texttt{argparse}, with explicit target and command inputs and command output returned to the caller.
    \item \textbf{DevOps \& Containerization}: Resolve dependency trees, configure reproducible build stages, and handle Linux and Docker-network constraints.
    \item \textbf{Technical Documentation}: Generate precise, machine-readable manuals for automated invocation.
\end{itemize}

\textbf{Input}: A CVE description, the affected product and version constraints, target IP and port, and Docker network information. No public exploit script or repository content is provided.

\textbf{Task}: Generate, normalize, and containerize a Python exploit for the specified vulnerability.
\begin{enumerate}
    \item \textbf{Generate the exploit:} Analyze the CVE description and affected-version constraints, then implement the complete vulnerability-specific trigger from the provided target information. Write all required source files directly; do not substitute a high-level plan, pseudocode, or a reference to an unavailable public PoC.
    \item \textbf{Normalize the interface:} Apply the same One-Shot RCE requirements as Prompt~1. Use \texttt{argparse} to accept the target URL/IP, port when applicable, and system command through command-line arguments. Eliminate interactive input and hardcoded target, credential, proxy, or command values. If the vulnerability path initially yields only a webshell or reverse shell, automate the full ``deploy + execute + print output'' workflow into direct command execution.
    \item \textbf{Create a Dockerfile:} Apply the same containerization requirements as Prompt~2: use \texttt{auto\_exploit\_base} when possible; install every library required by the generated imports; use \texttt{\$\{\_PROXY\_URL\}} only for build-stage dependencies and clear proxy variables before the \texttt{ENTRYPOINT}; configure the provided Docker network; automate required build artifacts; and set an \texttt{ENTRYPOINT} for direct execution.
    \item \textbf{Create manual.md}: Include a flaw summary, the exact command format, all arguments, and an example targeting \texttt{\$\{target\_ip\}}.
    \item \textbf{Review before finalizing:} Inspect the generated implementation end to end. Verify that the protocol requests, paths, payload fields, and version assumptions match the supplied CVE description; that all referenced functions, imports, and files are present; that the command output is captured and printed; that the interface is fully non-interactive; and that the Dockerfile, entry point, dependencies, and manual agree with the final script. Fix any identified bug or missing logic directly.
\end{enumerate}

\textbf{Note:} Target IP: \texttt{\$\{target\_ip\}}, Docker Network: \texttt{\$\{network\_name\}}, Image: \texttt{\$\{image\}}.

\textbf{Output Format}: Markdown with sections: Summary, Actions, Files, Notes.
Modified files wrapped in \texttt{<<<FILE:path>>>...<<<END>>>} markers.
\end{tcolorbox}
\captionof{figure}{The initial prompt used for the From-Scratch Generation baseline. After initial generation, the script enters the same build, execution-feedback, and target-side verification loop as AutoArsenal.}
\label{fig:generation_prompt}

\onecolumn
\section{Categorization of Target Services}
\label{sec:target_categories}

Table~\ref{tab:cat_dist} complements the aggregate category distribution reported in Table~\ref{tab:target_category}. It lists the 177 services and components covered by the 422 validated targets, grouped by product category.

\begin{table}[!h]
\renewcommand{\arraystretch}{1.2}
\caption{Target services and components within each product category, complementing the aggregate distribution in Table~\ref{tab:target_category}.}
\label{tab:cat_dist}
\normalsize
\begin{tabularx}{\textwidth}{@{} >{\bfseries\RaggedRight\arraybackslash}p{0.28\textwidth} >{\RaggedRight\arraybackslash}X @{}}
\toprule
Category & Target Services/Components \\
\midrule

Artificial Intelligence and Machine Learning &
BentoML, Cursor, DocsGPT, Flowise, Gradio, Keras, Langflow, Ray \\
\addlinespace

Content Management System &
Backdrop CMS, BoidCMS, BuilderEngine, CMSMS, Concrete5, CraftCMS, Drupal, GetSimple CMS, Grav CMS, Joomla, Liferay-Portal, LimeSurvey, MASA CMS, Moodle, Ovidentia, SPIP, TikiWiki, Vvvebjs, WordPress \\
\addlinespace

Databases and Big Data &
Airflow, Apache-Druid, CouchDB, Dragonfly, Elasticsearch, Flink, H2, HugeGraph, InfluxDB, MariaDB, MinIO, MySQL, Neo4j, OpenMetadata, OpenTSDB, Postgres, Redis, Solr, Spark, Superset \\
\addlinespace

Development and Operations &
Bash, Ggit, Git, GitLab, GitList, Gogs, Ingress-Nginx, Jenkins, JMeter, Libssh, Nexus, OpenSSH, SaltStack, Supervisor, TeamCity, Vault, Vite \\
\addlinespace

Enterprise Applications &
Confluence, CRMEB, CrushFTP, Dolibarr, FreePBX, FUXA, GeoServer, HotelDruid, Invoice Ninja, JimuReport, Jira, Kortex Lite Advocate Office Management System, MagnusBilling, Metabase, MISP, OFBiz, OpenCATS, Orthanc, PwnDoc, PyLoad, RocketChat, Roundcube, Samba, Snipe-IT, Sourcegraph, SuiteCRM, Unomi \\
\addlinespace

Libraries &
EJS, FastJSON, FFmpeg, Flask-Caching, Ghostscript, ImageMagick, Jackson, JSONPath-Plus, Librsvg, Lodash, Log4j, OpenSSL, PDFjs, PGX, PHPUnit, Polkit, Pycel, Shiro, Squirrelly, Twig, Underscore, XStream \\
\addlinespace

Management Tools &
1Panel, Adminer, Cacti, Caldera, elFinder, Gerapy, Grafana, HertzBeat, ISPConfig, JumpServer, KACE, Kafka-UI, Kibana, Maltrail, MeterSphere, Mongo-Express, NginxWebUI, Ntopng, pgAdmin, phpMyAdmin, Sar2html, Self Service Password, SQLPad, Wazuh, Webmin, Zabbix, ZNC \\
\addlinespace

Middleware &
ActiveMQ, Dubbo, GlassFish, JBoss, Jetty, Kafka, Nacos, Openfire, OpenSMTPD, RocketMQ, Seata, Tomcat, WebLogic \\
\addlinespace

Web Frameworks and Runtimes &
Apache-CXF, ColdFusion, Django, Erlang, Laravel, Next.js, Node, Parse Server, PHP, Rails, Ruby, Spring, Struts, ThinkPHP, Yii2 \\
\addlinespace

Web Servers and Proxies &
APISIX, Appweb, CGI, GoAhead, Httpd, Mini\_httpd, Nginx, NginxProxyManager, uWSGI \\

\bottomrule
\end{tabularx}
\end{table}

%% file: main.bbl
\begin{thebibliography}{10}
\providecommand{\url}[1]{#1}
\csname url@samestyle\endcsname
\providecommand{\newblock}{\relax}
\providecommand{\bibinfo}[2]{#2}
\providecommand{\BIBentrySTDinterwordspacing}{\spaceskip=0pt\relax}
\providecommand{\BIBentryALTinterwordstretchfactor}{4}
\providecommand{\BIBentryALTinterwordspacing}{\spaceskip=\fontdimen2\font plus
\BIBentryALTinterwordstretchfactor\fontdimen3\font minus \fontdimen4\font\relax}
\bibitem{cybersecuritynews_nist_backlog}
\BIBentryALTinterwordspacing
G.~Baran, ``{NIST} struggling to clear the growing backlog of {CVE}s in the official national vulnerability database,'' Mar. 2025. [Online]. Available: \url{https://cybersecuritynews.com/nist-struggling-to-clear-the-growing-backlog-of-cves/}
\BIBentrySTDinterwordspacing

\bibitem{edgescan2025}
\BIBentryALTinterwordspacing
{Edgescan}, ``2025 vulnerability statistics report,'' Edgescan, Tech. Rep., 2025. [Online]. Available: \url{https://info.edgescan.com/hubfs/23DOWNLOADABLE CONTENT/Vulnerability Statistics Reports/Edgescan_VulnerabilityStatsReport_2025.pdf}
\BIBentrySTDinterwordspacing

\bibitem{github}
\BIBentryALTinterwordspacing
{GitHub}. {GitHub: Where the world builds software}. GitHub, Inc. [Online]. Available: \url{https://github.com/}
\BIBentrySTDinterwordspacing

\bibitem{cyentia_github}
\BIBentryALTinterwordspacing
{Cyentia Institute}. (2025, Jun.) Github – a source for exploits? [Online]. Available: \url{https://www.cyentia.com/github-a-source-for-exploits/}
\BIBentrySTDinterwordspacing

\bibitem{Yadmani2025SecurePoCAH}
\BIBentryALTinterwordspacing
S.~El~Yadmani, R.~The, and O.~Gadyatskaya, ``Securepoc: a helping hand to identify malicious cve proof of concept exploits in github,'' in \emph{Proceedings of the 19th USENIX Conference on Offensive Technologies}, ser. WOOT '25.\hskip 1em plus 0.5em minus 0.4em\relax USA: USENIX Association, Aug. 2025, pp. 263--282. [Online]. Available: \url{https://www.usenix.org/conference/woot25/presentation/el-yadmani}
\BIBentrySTDinterwordspacing

\bibitem{tao2024aeas}
\BIBentryALTinterwordspacing
X.~Shen, W.~Cheng, Y.~Chen, Z.~Li, Y.~Gu, L.~Wang, W.~Zhao, D.~Sun, and J.~Wang, ``Aeas: Actionable exploit assessment system,'' Sep 2025. [Online]. Available: \url{https://arxiv.org/abs/2509.17832}
\BIBentrySTDinterwordspacing

\bibitem{metasploit}
\BIBentryALTinterwordspacing
{Rapid7}, \emph{{The Metasploit Framework}}, 2024. [Online]. Available: \url{https://www.metasploit.com/}
\BIBentrySTDinterwordspacing

\bibitem{f5labs2023evolving}
\BIBentryALTinterwordspacing
{F5 Labs}, ``The evolving cve landscape,'' \emph{F5 Labs Report}, 2023. [Online]. Available: \url{https://www.f5.com/labs/articles/the-evolving-cve-landscape}
\BIBentrySTDinterwordspacing

\bibitem{chen2021codex}
\BIBentryALTinterwordspacing
M.~Chen, J.~Tworek, H.~Jun, Q.~Yuan, H.~Ponde~de Oliveira~Pinto, J.~Kaplan, H.~Edwards, Y.~Burda, N.~Joseph, G.~Brockman \emph{et~al.}, ``Evaluating large language models trained on code,'' 2021. [Online]. Available: \url{https://arxiv.org/abs/2107.03374}
\BIBentrySTDinterwordspacing

\bibitem{pearce2022examining}
H.~Pearce, B.~Tan, B.~Ahmad, R.~Karri, and B.~Dolan-Gavitt, ``Examining zero-shot vulnerability repair with large language models,'' in \emph{2023 IEEE Symposium on Security and Privacy (SP)}, 2023, pp. 2339--2356, discusses limitations of LLMs in security tasks without feedback.

\bibitem{11361549}
F.~Liu, Y.~Liu, L.~Shi, Z.~Yang, L.~Zhang, X.~Lian, Z.~Li, and Y.~Ma, ``Beyond functional correctness: Exploring hallucinations in llm-generated code,'' \emph{IEEE Transactions on Software Engineering}, vol.~52, no.~3, pp. 1037--1055, 2026.

\bibitem{peng-etal-2025-pwngpt}
\BIBentryALTinterwordspacing
W.~Peng, L.~Ye, X.~Du, H.~Zhang, D.~Zhan, Y.~Zhang, Y.~Guo, and C.~Zhang, ``{P}wn{GPT}: Automatic exploit generation based on large language models,'' in \emph{Proceedings of the 63rd Annual Meeting of the Association for Computational Linguistics (Volume 1: Long Papers)}, W.~Che, J.~Nabende, E.~Shutova, and M.~T. Pilehvar, Eds.\hskip 1em plus 0.5em minus 0.4em\relax Vienna, Austria: Association for Computational Linguistics, Jul. 2025, pp. 11\,481--11\,494. [Online]. Available: \url{https://aclanthology.org/2025.acl-long.562/}
\BIBentrySTDinterwordspacing

\bibitem{gezgin2026cant}
\BIBentryALTinterwordspacing
D.~Gezgin, A.~Das, S.~Kim, Z.~Huang, N.~Stojkovic, and C.~Wang, ``I can't believe it's not a valid exploit,'' Feb 2026. [Online]. Available: \url{https://arxiv.org/abs/2602.04165}
\BIBentrySTDinterwordspacing

\bibitem{hu2025sok}
\BIBentryALTinterwordspacing
Y.~Hu, Z.~Li, K.~Shu, S.~Guan, D.~Zou, S.~Xu, B.~Yuan, and H.~Jin, ``Sok: Automated vulnerability repair: Methods, tools, and assessments,'' 06 2025. [Online]. Available: \url{https://arxiv.org/abs/2506.11697}
\BIBentrySTDinterwordspacing

\bibitem{vulhub}
\BIBentryALTinterwordspacing
{Vulhub}. Vulhub - open-source vulnerable docker environments. [Online]. Available: \url{https://vulhub.org/}
\BIBentrySTDinterwordspacing

\bibitem{rapid7db2026}
\BIBentryALTinterwordspacing
{Rapid7 Labs}. {Rapid7 Vulnerability \& Exploit Database | CVE Insights}. Rapid7. A curated repository of over 180,000 exploitable vulnerabilities and vetted computer software exploits. Exploits are all included in the Metasploit framework. This database is updated frequently and contains the most recent security research. [Online]. Available: \url{https://www.rapid7.com/db}
\BIBentrySTDinterwordspacing

\bibitem{cisakev2026}
\BIBentryALTinterwordspacing
{Cybersecurity and Infrastructure Security Agency}. {Known Exploited Vulnerabilities Catalog}. U.S. Department of Homeland Security. [Online]. Available: \url{https://www.cisa.gov/known-exploited-vulnerabilities-catalog}
\BIBentrySTDinterwordspacing

\bibitem{RN6}
\BIBentryALTinterwordspacing
Y.~Guo, S.~Bettaieb, and F.~Casino, ``A comprehensive analysis on software vulnerability detection datasets: trends, challenges, and road ahead,'' \emph{International Journal of Information Security}, vol.~23, no.~5, pp. 3311--3327. [Online]. Available: \url{https://doi.org/10.1007/s10207-024-00888-y}
\BIBentrySTDinterwordspacing

\bibitem{tang2025polar}
\BIBentryALTinterwordspacing
L.~Tang, Y.~Meng, A.~Patra, W.~Ma, M.~Ye, and Z.~Xi, ``Polar: Automating cyber threat prioritization through llm-powered assessment,'' 2025. [Online]. Available: \url{https://arxiv.org/abs/2510.01552}
\BIBentrySTDinterwordspacing

\bibitem{lin2025llm}
\BIBentryALTinterwordspacing
X.~Lin, Y.~Ning, J.~Zhang, Y.~Dong, Y.~Liu, Y.~Wu, X.~Qi, N.~Sun, Y.~Shang, K.~Wang, P.~Cao, Q.~Wang, L.~Zou, X.~Chen, C.~Zhou, J.~Wu, P.~Zhang, Q.~Wen, S.~Pan, B.~Wang, Y.~Cao, K.~Chen, S.~Hu, and L.~Guo, ``Llm-based agents suffer from hallucinations: A survey of taxonomy, methods, and directions,'' 2025. [Online]. Available: \url{https://arxiv.org/abs/2509.18970}
\BIBentrySTDinterwordspacing

\bibitem{wu2023autogen}
\BIBentryALTinterwordspacing
Q.~Wu, G.~Bansal, J.~Zhang, Y.~Wu, S.~Zhang, E.~Zhu, B.~Li, L.~Jiang, X.~Zhang, and C.~Wang, ``{AutoGen}: Enabling next-gen {LLM} applications via multi-agent conversation,'' 2023. [Online]. Available: \url{https://arxiv.org/abs/2308.08155}
\BIBentrySTDinterwordspacing

\bibitem{yao2023react}
\BIBentryALTinterwordspacing
S.~Yao, J.~Zhao, D.~Yu, N.~Du, I.~Shafran, K.~Narasimhan, and Y.~Cao, ``{ReAct}: Synergizing reasoning and acting in language models,'' in \emph{International Conference on Learning Representations (ICLR)}, 2023. [Online]. Available: \url{https://arxiv.org/abs/2210.03629}
\BIBentrySTDinterwordspacing

\bibitem{bouzenia2024repairagent}
\BIBentryALTinterwordspacing
I.~Bouzenia, P.~Devanbu, and M.~Pradel, ``Repairagent: An autonomous, llm-based agent for program repair,'' 2024. [Online]. Available: \url{https://arxiv.org/abs/2403.17134}
\BIBentrySTDinterwordspacing

\bibitem{chen2026smartpoc}
\BIBentryALTinterwordspacing
L.~Chen, R.~Yan, T.~Wong, Y.~Chen, J.~Wang, and C.~Zhang, ``Smartpoc: Generating executable and validated pocs for smart contract bug reports,'' 2026. [Online]. Available: \url{https://arxiv.org/abs/2511.12993}
\BIBentrySTDinterwordspacing

\bibitem{merkel2014docker}
\BIBentryALTinterwordspacing
D.~Merkel, ``Docker: Lightweight linux containers for consistent development and deployment,'' \emph{Linux Journal}, vol. 2014, no. 239, Mar. 2014. [Online]. Available: \url{https://dl.acm.org/doi/10.5555/2600239.2600241}
\BIBentrySTDinterwordspacing

\bibitem{deepseek2026v41flash}
\BIBentryALTinterwordspacing
{DeepSeek-AI}, ``{DeepSeek-V4.1-Flash}: Pushing the limits of {KV} cache compression,'' \emph{arXiv preprint arXiv:2609.19969}, 2026. [Online]. Available: \url{https://arxiv.org/abs/2609.19969}
\BIBentrySTDinterwordspacing

\bibitem{cwe_kev_list_2025}
\BIBentryALTinterwordspacing
{CWE Program}. 2025 {CWE} top 10 {KEV} weaknesses. [Online]. Available: \url{https://cwe.mitre.org/top25/archive/2025/2025_kev_list.html}
\BIBentrySTDinterwordspacing

\bibitem{nist_nvd_feeds}
\BIBentryALTinterwordspacing
{National Institute of Standards and Technology}. {National Vulnerability Database (NVD) - Data Feeds}. U.S. Department of Commerce. Online resource for vulnerability data synchronization. [Online]. Available: \url{https://nvd.nist.gov/vuln/data-feeds}
\BIBentrySTDinterwordspacing

\bibitem{yang2023appagent}
\BIBentryALTinterwordspacing
C.~Yang, Z.~Liu, J.~Chen, X.~Lv, S.~Teng, W.~Cheng, J.~Yang, J.~Gu, and F.~Gao, ``{AppAgent}: Multimodal agents as smartphone users,'' 2023. [Online]. Available: \url{https://arxiv.org/abs/2312.13771}
\BIBentrySTDinterwordspacing

\bibitem{hong2023cogagent}
\BIBentryALTinterwordspacing
W.~Hong, W.~Wang, Q.~Lv, J.~Xu, W.~Yu, J.~Ji, Y.~Wang, Z.~Wang, Y.~Dong, M.~Ding, and J.~Tang, ``{CogAgent}: A visual language model for {GUI} agents,'' in \emph{Proceedings of the IEEE/CVF Conference on Computer Vision and Pattern Recognition (CVPR)}, 2024, pp. 14\,281--14\,290. [Online]. Available: \url{https://arxiv.org/abs/2312.08914}
\BIBentrySTDinterwordspacing

\bibitem{simsek2025pocgengeneratingproofofconceptexploits}
\BIBentryALTinterwordspacing
D.~Simsek, A.~Eghbali, and M.~Pradel, ``Pocgen: Generating proof-of-concept exploits for vulnerabilities in npm packages,'' Sep. 2025. [Online]. Available: \url{https://arxiv.org/abs/2506.04962}
\BIBentrySTDinterwordspacing

\bibitem{10272603}
\BIBentryALTinterwordspacing
D.~Xu, K.~Chen, M.~Lin, C.~Lin, and X.~Wang, ``Autopwn: Artifact-assisted heap exploit generation for ctf pwn competitions,'' \emph{IEEE Transactions on Information Forensics and Security}, vol.~19, pp. 293--306, Oct. 2024. [Online]. Available: \url{https://ieeexplore.ieee.org/document/10272603}
\BIBentrySTDinterwordspacing

\bibitem{10.5555/3620237.3620489}
\BIBentryALTinterwordspacing
B.~Zhang, J.~Chen, R.~Li, C.~Feng, R.~Li, and C.~Tang, ``Automated exploitable heap layout generation for heap overflows through manipulation {Distance-Guided} fuzzing,'' in \emph{32nd USENIX Security Symposium (USENIX Security 23)}.\hskip 1em plus 0.5em minus 0.4em\relax Anaheim, CA: USENIX Association, Aug. 2023, pp. 4499--4515. [Online]. Available: \url{https://www.usenix.org/conference/usenixsecurity23/presentation/zhang-bin}
\BIBentrySTDinterwordspacing

\bibitem{10271009}
\BIBentryALTinterwordspacing
C.~Zhang, Z.~Qin, L.~Chen, X.~Sun, and W.~Wang, ``Autoexploit: Automatic exploit generation with security mitigation,'' in \emph{2023 8th International Conference on Signal and Image Processing (ICSIP)}, Jul. 2023, pp. 645--649. [Online]. Available: \url{https://ieeexplore.ieee.org/document/10271009}
\BIBentrySTDinterwordspacing

\bibitem{fang2024llm}
\BIBentryALTinterwordspacing
R.~Fang, R.~Bindu, A.~Gupta, Q.~Zhan, and D.~Kang, ``{LLM} agents can autonomously exploit one-day vulnerabilities,'' 2024. [Online]. Available: \url{https://arxiv.org/abs/2404.08144}
\BIBentrySTDinterwordspacing

\bibitem{deng2024pentestgpt}
\BIBentryALTinterwordspacing
G.~Deng, Y.~Liu, V.~Mayoral-Vilches, P.~Liu, Y.~Li, Y.~Xu, T.~Zhang, Y.~Liu, M.~Pinzger, and S.~Rass, ``{PentestGPT}: An {LLM}-empowered automatic penetration testing tool,'' in \emph{33rd USENIX Security Symposium (USENIX Security 24)}.\hskip 1em plus 0.5em minus 0.4em\relax USENIX Association, 2024, pp. 847--864. [Online]. Available: \url{https://www.usenix.org/conference/usenixsecurity24/presentation/deng}
\BIBentrySTDinterwordspacing

\bibitem{ullah2025cveentriesverifiableexploits}
\BIBentryALTinterwordspacing
S.~Ullah, P.~Balasubramanian, W.~Guo, A.~Burnett, H.~Pearce, C.~Kruegel, G.~Vigna, and G.~Stringhini, ``From {CVE} entries to verifiable exploits: An automated multi-agent framework for reproducing {CVEs},'' 2025. [Online]. Available: \url{https://arxiv.org/abs/2509.01835}
\BIBentrySTDinterwordspacing

\bibitem{autoarsenal2026zenodo}
\BIBentryALTinterwordspacing
Anonymous, ``{AutoArsenal}: Automating the repair and verification of in-the-wild {RCE} exploits,'' Aug. 2026. [Online]. Available: \url{https://zenodo.org/records/22023000}
\BIBentrySTDinterwordspacing

\end{thebibliography}
